\documentclass[10pt,fleqn,letterpaper]{article}
\usepackage[english]{babel}
\usepackage{times,mathptmx}
\usepackage[T1]{fontenc}
\usepackage{amsmath,amsfonts,amssymb}
\usepackage{graphicx,xcolor,booktabs,array,tabularx}
\usepackage{authblk}
\usepackage[left=2cm,right=2cm,top=2.25cm,bottom=2.25cm,headheight=13pt]{geometry}
\usepackage[labelfont={bf,sf},labelsep=period,justification=raggedright]{caption}
\usepackage{hyperref}
\usepackage[superscript,biblabel,nomove]{cite}
\usepackage{fancyhdr,lastpage}
\usepackage{titlesec}
\usepackage{microtype}
\usepackage{xurl}
\hypersetup{colorlinks=true,allcolors=blue}

\titleformat{\section}{\large\sffamily\bfseries}{\thesection}{0.5em}{}
\titleformat{\subsection}{\sffamily\bfseries}{\thesubsection}{0.5em}{}
\titlespacing*{\section}{0pt}{3ex plus 4pt minus 3pt}{5pt}
\titlespacing*{\subsection}{0pt}{2.5ex plus 3pt minus 2pt}{0pt}
\makeatletter
\renewcommand{\@biblabel}[1]{\textbf{#1.}}
\renewcommand{\@maketitle}{%
  \vspace*{-36pt}%
  {\raggedright\sffamily\bfseries\fontsize{20}{25}\selectfont\@title\par}%
  \vskip10pt
  {\raggedright\sffamily\fontsize{12}{16}\selectfont\@author\par}%
  \vskip18pt}
\makeatother
\renewenvironment{abstract}{%
  \par\noindent{\large\sffamily\textbf{ABSTRACT}}\par
  \vskip10pt\begingroup\sffamily\small\noindent\ignorespaces
}{\par\endgroup\vskip25pt}
\date{}
\hypersetup{pdftitle={Improving tropical cyclone representation in training data for global machine-learning weather prediction},pdfauthor={Zeyi Niu, Wei Huang, Zhuo Wang, Bo Qin, Yongqiang Sun, Zhaoyang Huo, Haofei Sun, Xinhai Han, Renlong Hang, Mu Mu}}

\title{Improving tropical cyclone representation in training data for global machine-learning weather prediction}

\author[1]{Zeyi Niu}
\author[1,*]{Wei Huang}
\author[2]{Zhuo Wang}
\author[3]{Bo Qin}
\author[4]{Yongqiang Sun}
\author[1]{Zhaoyang Huo}
\author[1]{Haofei Sun}
\author[1]{Xinhai Han}
\author[5]{Renlong Hang}
\author[6]{Mu Mu}

\affil[1]{Shanghai Typhoon Institute, and Key Laboratory of Numerical Modeling for Tropical Cyclone, China Meteorological Administration, Shanghai 200030, China.}
\affil[2]{Department of Climate, Meteorology and Atmospheric Sciences, University of Illinois Urbana-Champaign, Urbana, Illinois 61801, United States.}
\affil[3]{College of Computer Science and Technology, Tongji University, Shanghai 201804, China.}
\affil[4]{School of Atmospheric Sciences, Nanjing University, Nanjing 210023, China.}
\affil[5]{School of Computer Science (School of Software), Nanjing University of Information Science and Technology, Nanjing 210044, China.}
\affil[6]{Department of Atmospheric and Oceanic Sciences, and Institute of Atmospheric Sciences, Fudan University, Shanghai 200438, China.}
\affil[*]{e-mail: \href{mailto:huangw@typhoon.org.cn}{huangw@typhoon.org.cn}}

\begin{document}
\raggedbottom
\maketitle
\thispagestyle{empty}

\begin{abstract}
Global machine-learning weather prediction (MLWP) models predict tropical cyclone (TC) tracks with high skill. However, they often oversmooth inner-core vortex structures and underestimate extreme TC intensities. This limitation may stem from systematic vortex damping in training reanalyses and the diluted weight of rare extremes during global optimization. Here we improve TC representation in the fifth-generation ECMWF atmospheric reanalysis (ERA5) via observation-constrained vortex reconstruction on a global 0.25\ensuremath{^{\circ}} grid. We also strengthen model learning on extreme TC samples to build HITS-G, a global MLWP model based on a graph neural network (GNN) and Transformer architecture. Evaluations across 2024--2025 western North Pacific TCs show that HITS-G outperforms the ECMWF Integrated Forecasting System (ECMWF-IFS) in track skill and matches the ECMWF Artificial Intelligence Forecasting System (ECMWF-AIFS). For intensity, HITS-G substantially outperforms both ECMWF-IFS and ECMWF-AIFS while matching Google's WeatherNext Cyclones (WN-C). It also captures intensity evolution and peak values across multiple rapid intensification and rapid weakening events. Crucially, near-surface wind forecasts from HITS-G resolve compact inner-core structures missed by other MLWP models and agree better with spaceborne synthetic aperture radar (SAR) observations. These results show that preserving intensity-structure consistency in training data and increasing the optimization weight of extremes can markedly advance global MLWP forecasts of extreme TCs without finer grid resolution.
\end{abstract}

% --- Article ---
\section*{Introduction}

Tropical cyclones (TCs) are among the most destructive natural hazards worldwide. They cause severe coastal disasters through extreme winds, storm surges and torrential rainfall\cite{ref1,ref2}, and climate warming is further amplifying these risks\cite{ref3,ref4,ref5,ref6,ref7,ref8}. Recently, global machine-learning weather prediction (MLWP) models trained mainly on atmospheric reanalyses\cite{ref9} have emerged, including FourCastNet, PanGu, GraphCast, FuXi, FengWu, the ECMWF Artificial Intelligence Forecasting System (ECMWF-AIFS), NeuralGCM, GenCast and Aurora\cite{ref10,ref11,ref12,ref13,ref14,ref15,ref16,ref17,ref18,ref19}. For medium-range TC track forecasting, these models now match or surpass leading operational numerical weather prediction (NWP) systems such as the 9~km ECMWF Integrated Forecasting System (ECMWF-IFS)\cite{ref11,ref12,ref13,ref14,ref15,ref20,ref21,ref22,ref23,ref24}. Nevertheless, TC intensity prediction remains a major challenge. This difficulty is especially acute for rapid intensification (RI), typically defined as a 24~h increase in 10~m maximum sustained wind speed of at least 30~kt\cite{ref5,ref25,ref26,ref27,ref28}. Intensity evolution involves nonlinear multi-scale interactions among synoptic steering flow, vertical wind shear, inner-core boundary-layer convergence and diabatic heating\cite{ref29,ref30,ref31,ref32,ref33}. Even when a model predicts peak intensity accurately, it may still misjudge RI onset timing or misplace the strongest winds. Accurately representing both temporal intensity evolution and spatial inner-core wind structure is therefore essential for TC forecasting.

Mainstream global MLWP models still systematically underestimate TC intensity, oversmooth inner-core wind fields and miss RI events\cite{ref23,ref34,ref35,ref36,ref37,ref38,ref39,ref40,ref41}. Previous studies have addressed these limitations along two main pathways. The first uses global MLWP forecasts to drive separately trained downstream models for bias correction, spatial downscaling or regional prediction\cite{ref37,ref42,ref43,ref44,ref45,ref46,ref47,ref48}. Under such one-way forcing, however, local downstream improvements cannot feed back into subsequent global forecast steps. The second pathway, represented by Google DeepMind's WeatherNext Cyclones (WN-C)\cite{ref49,ref50}, jointly learns from global atmospheric reanalyses and best-track records from the International Best Track Archive for Climate Stewardship (IBTrACS)\cite{ref51}. Along with global atmospheric fields, WN-C outputs scalar cyclone track, intensity and quadrant wind radii. Although these scalar metrics constrain bulk storm features, they do not uniquely determine the two-dimensional gridded wind distribution\cite{ref52,ref53,ref54}. This raises a central question: can a global MLWP model accurately predict TC track and intensity while reproducing physically consistent inner-core structures directly in its gridded wind field?

The answer is closely linked to how training data represent extreme weather processes. Removing intense TCs from the training set markedly degrades the skill of a global MLWP model (FourCastNet) on Category 5 hurricanes\cite{ref55,ref56}. This result indicates that MLWP models struggle to extrapolate beyond the intensity range covered by their training data\cite{ref55,ref56,ref57}. Even when a major TC is included in the training period, its represented intensity can remain far weaker than observed. Because of coarse resolution, limited inner-core observations and data-assimilation smoothing, the fifth-generation ECMWF atmospheric reanalysis (ERA5) systematically underestimates peak TC winds and weakens inner-core structures\cite{ref9,ref58,ref59,ref60,ref61,ref62}. In addition, TC inner cores cover a small area and RI events are rare, so their errors contribute very little to globally averaged training losses\cite{ref34,ref63,ref64,ref65}. We therefore hypothesize that global MLWP skill for intense TCs depends on both vortex fidelity in the training data and the training weight given to intense and RI samples.

Guided by this insight, we extend vortex initialization concepts from operational NWP\cite{ref66,ref67,ref68} to historical reanalysis reconstruction. Using global IBTrACS best-track records\cite{ref51}, we reconstruct near-surface TC wind and sea-level pressure fields directly on the native 0.25\ensuremath{^{\circ}} ERA5 grid. We then combine this reconstructed dataset with a multi-stage training strategy targeting TC inner cores and RI episodes to develop the Hybrid Intelligent Typhoon System-Global (HITS-G)\cite{ref42}. Across 2024--2025 western North Pacific TCs, HITS-G maintains strong track skill while alleviating the systematic underestimation of peak winds. It also captures several RI events missed by other deterministic models. Beyond scalar intensity skill, near-surface winds from HITS-G reproduce compact inner-core structures that elude other global MLWP models. In Super Typhoons Yagi and Krathon, the forecast wind fields further capture the main asymmetric distribution of intense winds around the eye.

These results highlight the importance of training-data quality for extreme weather forecasting\cite{ref55,ref56,ref57}. When key physical structures and their evolution are systematically damped in training data, a model will inherit corresponding biases in real-atmosphere forecasts even if it reproduces the training statistics faithfully. Building training datasets for extreme weather prediction must therefore consider not only how many extreme events are sampled, but also which physical features governing storm development are preserved\cite{ref57}.

\section*{Results}

\subsection*{Improved tropical cyclone representation in reconstructed reanalysis}

We applied a flow-dependent vortex reconstruction method within a bounded storm domain to all TCs in ERA5 from 1979 to 2025. Constrained by IBTrACS storm position, intensity and wind-radius information, this procedure reconstructed near-surface wind and mean sea-level pressure (MSLP) structures to produce the ERA5new archive (Fig.~1a,b; Methods). Paired comparisons on identical storm samples reveal the structural deficits of native ERA5 and their recovery in ERA5new (Fig.~1c--f). In native ERA5, inner-core 10~m maximum sustained wind speed (\(V_{\max}\)) saturates above 35--40~m~s\ensuremath{^{-1}} and central pressures remain far too shallow. By contrast, ERA5new closely follows the 1:1 line across the entire observed intensity spectrum, reducing the \(V_{\max}\) mean absolute error (MAE) from 11.17~m~s\ensuremath{^{-1}} to 0.11~m~s\ensuremath{^{-1}}. For Category 5 Hurricane Katrina, ERA5new preserves the native vortex centre, asymmetric wind pattern and outer environmental flow. At the same time, it restores the broad, weak ERA5 circulation into a compact high-wind ring and deep low-pressure centre (Fig.~1c,d). Because best-track intensities serve directly as reconstruction constraints, this agreement reflects historical fitting fidelity. This dataset provides a foundation for training global MLWP models to predict TC intensity and structure.

\begin{figure}[!htbp]
\centering
\includegraphics[width=\linewidth,height=.795\textheight,keepaspectratio]{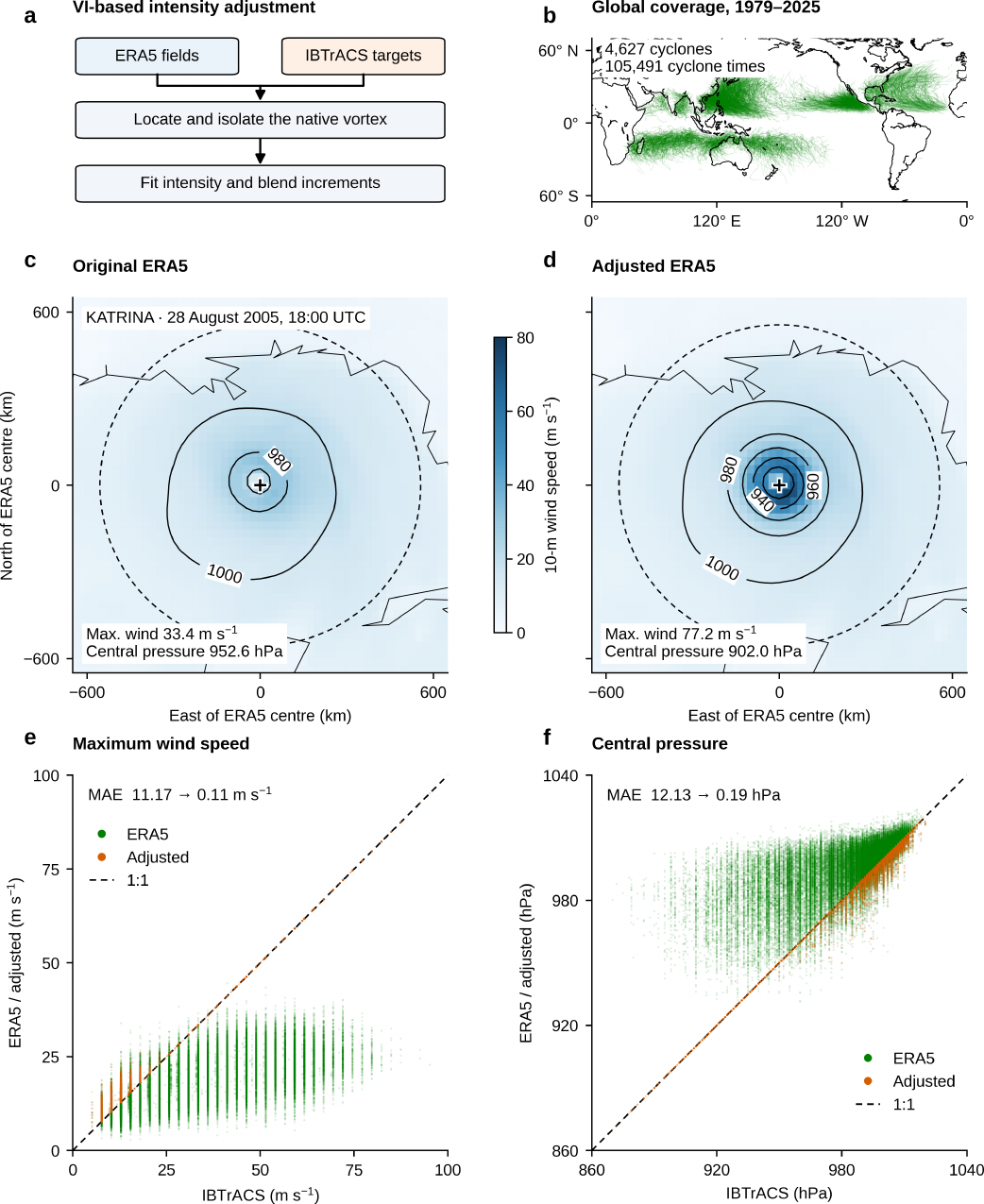}
\caption{\textbf{Reconstruction of near-surface tropical cyclone wind and pressure fields in ERA5 for 1979--2025.} \textbf{a}, Schematic workflow of ERA5 vortex reconstruction. \textbf{b}, Global distribution of TC tracks from 1979 to 2025. \textbf{c}, \textbf{d}, Near-surface structure of Hurricane Katrina at 18:00 Coordinated Universal Time (UTC) on 28 August 2005 in native ERA5 (\textbf{c}) and ERA5new (\textbf{d}). Shading denotes 10~m wind speed (m s\ensuremath{^{-1}}), contours show MSLP (hPa), crosses mark the ERA5 vortex centre and dashed circles indicate the outer reconstruction boundary. \textbf{e}, \textbf{f}, Scatter comparisons of \(V_{\max}\) (\textbf{e}) and central pressure (\textbf{f}) in native ERA5 (green) and ERA5new (orange) against IBTrACS targets; dashed lines denote the 1:1 line.}
\label{fig:1}
\end{figure}

\subsection*{Global medium-range weather and tropical cyclone forecast skill}

Using 1979--2022 ERA5new data, we combined single-step global pretraining with TC-focused multi-stage fine-tuning to build HITS-G. HITS-G is a spherical GNN and Transformer model operating on a 0.25\ensuremath{^{\circ}} global grid at 6~h steps (Methods). Evaluations across January, April, July and October 2024 confirm that this TC-focused training preserves strong large-scale weather forecast skill. For 1--5-day global 500~hPa geopotential height (Z500) anomaly correlation coefficient (ACC), HITS-G consistently outperforms operational 9~km ECMWF-IFS and slightly exceeds ECMWF-AIFS, remaining above 0.95 at day 5 (Fig.~2a). Over the tropics (20\ensuremath{^{\circ}} S--20\ensuremath{^{\circ}} N), HITS-G substantially outperforms both ECMWF-IFS and ECMWF-AIFS in Z500 ACC (Fig.~2b). HITS-G also achieves consistent global root-mean-square error (RMSE) improvements over ECMWF-IFS across surface variables, including 2~m temperature (T2m), MSLP, 10~m zonal wind (U10) and 10~m meridional wind (V10). Similar RMSE gains hold across upper-air wind, temperature, geopotential height and specific humidity from 100 to 1,000~hPa (Fig.~2c--h).

\begin{figure}[!htbp]
\centering
\includegraphics[width=\linewidth,height=.82\textheight,keepaspectratio]{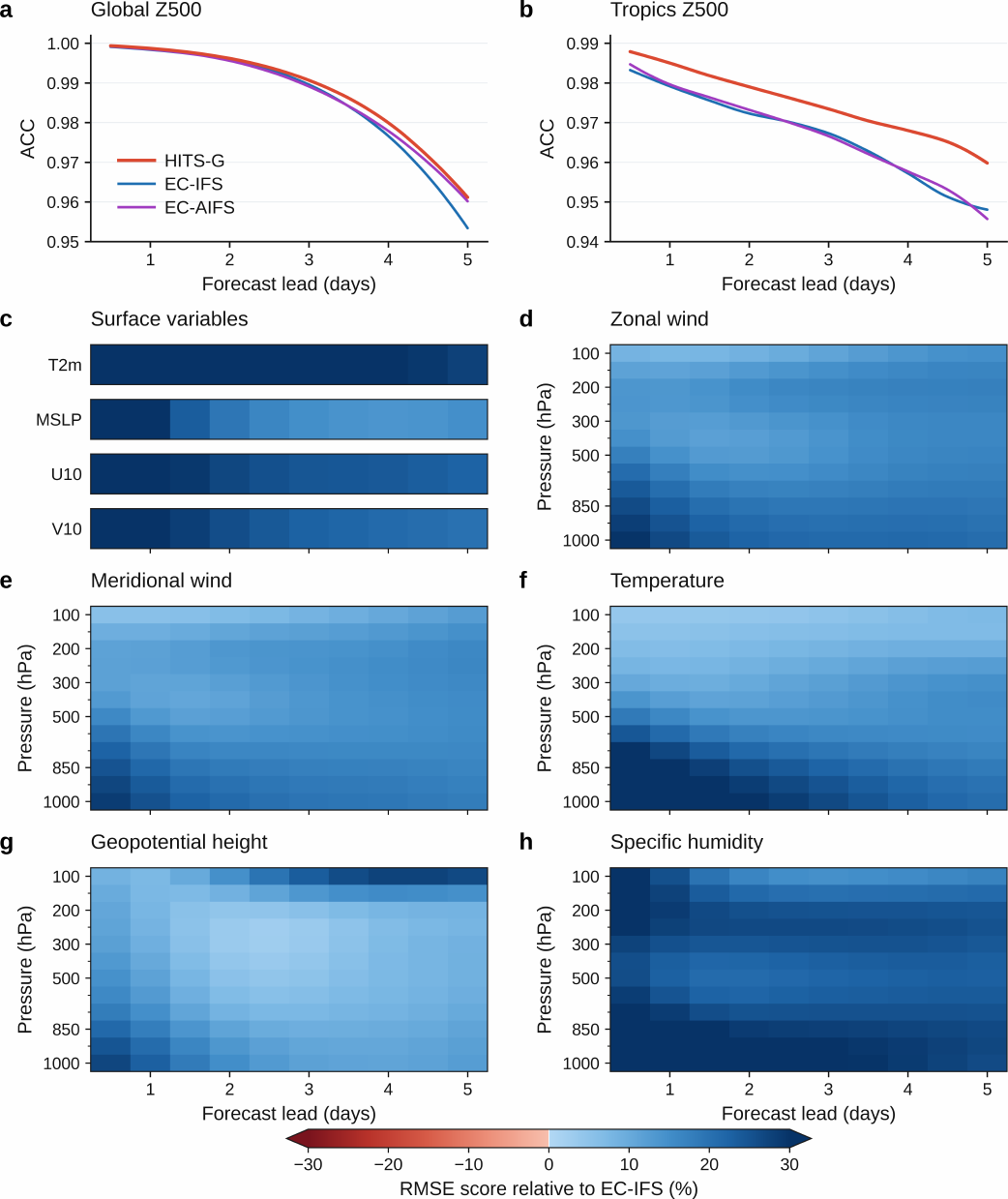}
\caption{\textbf{Global forecast verification of HITS-G across January, April, July and October 2024.} \textbf{a}, \textbf{b}, Z500 anomaly correlation coefficient (ACC) over 1--5-day lead times for HITS-G, ECMWF-IFS and ECMWF-AIFS globally (\textbf{a}) and over the tropics (20\ensuremath{^{\circ}} S--20\ensuremath{^{\circ}} N, \textbf{b}). \textbf{c}--\textbf{h}, Global RMSE skill score of HITS-G relative to ECMWF-IFS (\%) for surface variables (\textbf{c}), zonal wind (\textbf{d}), meridional wind (\textbf{e}), temperature (\textbf{f}), geopotential height (\textbf{g}) and specific humidity (\textbf{h}).}
\label{fig:2}
\end{figure}

Taking China Meteorological Administration (CMA) best-track data\cite{ref69,ref70} as ground truth, we evaluated homogeneous TC forecasts over the western North Pacific during 2024--2025. Baseline systems include 9~km physics-based ECMWF-IFS\cite{ref20,ref21}, ECMWF-AIFS\cite{ref15}, three mainstream 0.25\ensuremath{^{\circ}} global MLWP models (FuXi\cite{ref13}, PanGu\cite{ref11} and FengWu\cite{ref14}) and Google DeepMind's operational probabilistic ensemble system WN-C\cite{ref49,ref50}. WN-C shares a similar probabilistic framework with WeatherNext 2, and official operational WN-C products are used here. In homogeneous 2024 deterministic comparisons, HITS-G produces lower track errors than ECMWF-IFS and FuXi at all 12--120~h lead times. It also outperforms PanGu and FengWu at most lead times and leads ECMWF-AIFS within 108~h (Fig.~3a,b). Across the 2024--2025 homogeneous sample, HITS-G achieves the lowest overall mean track error among all six deterministic models, second only to the WN-C ensemble mean\cite{ref17,ref49} (Supplementary Fig.~1). In cases with complex steering transitions, HITS-G accurately captures the westward path of Super Typhoon Yagi across the northern South China Sea. It also reproduces the quasi-stationary loop of Krathon in the Bashi Channel and its terrain-modulated\cite{ref71,ref72} landfall in southwestern Taiwan, as well as the westward and looping tracks of Trami and Yinxing across Luzon (Fig.~3c--f). Note that TC positions and intensities in HITS-G forecasts are extracted with a learned artificial intelligence (AI) tracker, which improves intensity extraction over a conventional objective tracker (Supplementary Fig.~2; Methods).

\begin{figure}[!htbp]
\centering
\includegraphics[width=\linewidth,height=.805\textheight,keepaspectratio]{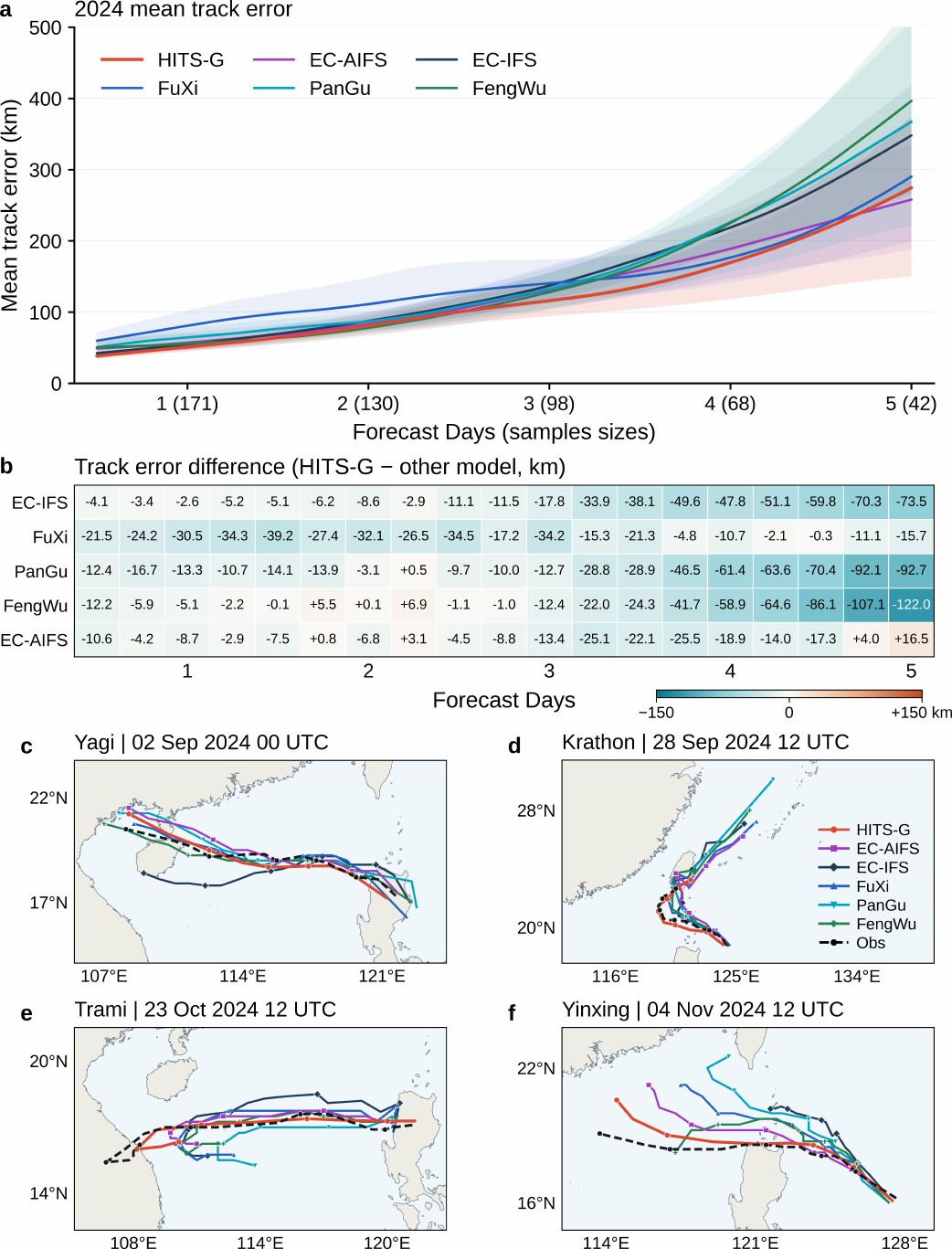}
\caption{\textbf{Western North Pacific tropical cyclone track verification for 2024.} \textbf{a}, Homogeneous mean track error (km) from 12 to 120~h (every 6~h) across deterministic models; shading indicates 95\% confidence intervals and numbers in parentheses show sample sizes. \textbf{b}, Mean track error difference (HITS-G minus baseline model, km); blue-green indicates lower error for HITS-G and orange indicates larger error. \textbf{c}--\textbf{f}, Forecast tracks (coloured solid lines) and CMA best tracks (black dashed lines) for Yagi (\textbf{c}), Krathon (\textbf{d}), Trami (\textbf{e}) and Yinxing (\textbf{f}). Initializations are 00:00 UTC on 2 September 2024 and 12:00 UTC on 28 September, 23 October and 4 November 2024, respectively.}
\label{fig:3}
\end{figure}

Intensity verification reveals wide performance gaps across modelling paradigms (Fig.~4a,b). Conventional 0.25\ensuremath{^{\circ}} MLWP models trained directly on native ERA5, along with ECMWF-AIFS, severely underestimate TC intensity across days 1--5 and trail ECMWF-IFS. By contrast, HITS-G largely eliminates peak wind underestimation directly within its 0.25\ensuremath{^{\circ}} global forecast fields. It reduces 1--5-day \(V_{\max}\) MAE to 3.9--7.3~m~s\ensuremath{^{-1}}, substantially outperforming ECMWF-IFS and ECMWF-AIFS while matching WN-C (Fig.~4a). At the same time, HITS-G achieves the lowest storm-centre minimum sea-level pressure (also denoted MSLP) MAE among all seven systems at every lead time (Fig.~4b). Initial-condition ablation experiments further show that initial near-surface vortex reconstruction scarcely affects track skill but markedly reduces short-range intensity error within 48~h. Crucially, even when initialized from unreconstructed analyses, HITS-G develops strong vortices during autoregressive rollouts and converges to the same intensity skill at 60--120~h (Supplementary Fig.~3).

For rapid intensity change events, conventional MLWP models fail to detect any RI episodes under either wind or pressure criteria. By contrast, both HITS-G and WN-C show meaningful forecast skill for RI and rapid weakening (RW). WN-C achieves a higher wind-based RI critical success index (CSI), whereas HITS-G holds a slight edge in pressure-based RI and RW scores (Supplementary Fig.~4). In representative strong TCs, HITS-G reaches realistic RI peak intensities in Gaemi and Ampil. It also avoids premature false intensification and captures RI onset timing in Kong-Rey and Man-Yi. Furthermore, HITS-G reproduces the RW stages of Shanshan, Yagi, Krathon and Kong-Rey, showing peak underestimation and early timing mainly in Yinxing (Fig.~4c--k). Sequential forecasts of Super Typhoon Yagi (2024)\cite{ref73} and Super Typhoon Ragasa (2025) further confirm wind-pressure consistency. Conventional MLWP models remain capped below a modest wind threshold, and WN-C matches HITS-G in peak wind speed but predicts noticeably shallower central pressures. HITS-G, however, consistently predicts super-typhoon peak winds together with matching deep low-pressure centres (Supplementary Figs.~5 and 6).

\begin{figure}[!htbp]
\centering
\includegraphics[width=\linewidth,height=.76\textheight,keepaspectratio]{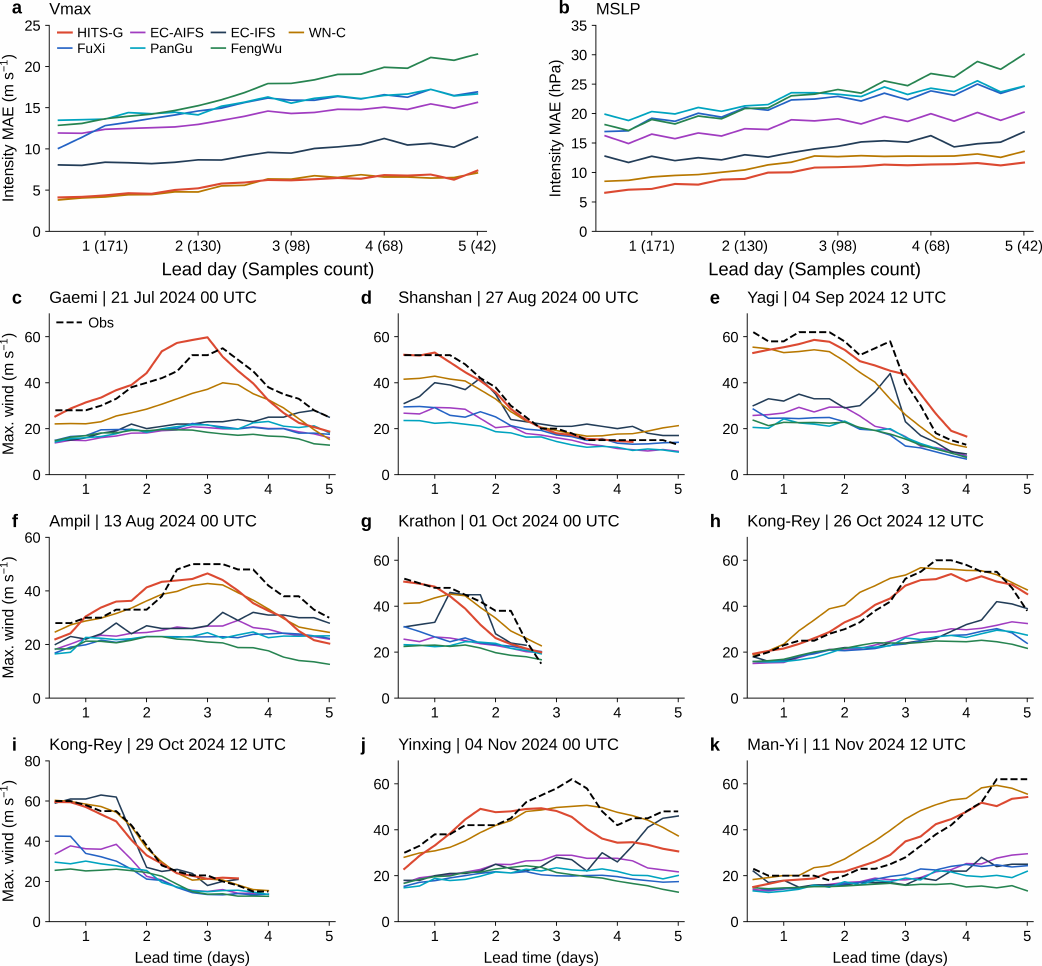}
\caption{\textbf{Western North Pacific tropical cyclone intensity verification for 2024.} \textbf{a}, \textbf{b}, MAE of 10~m maximum sustained wind speed (\(V_{\max}\), m s\ensuremath{^{-1}}, \textbf{a}) and minimum sea-level pressure (MSLP, hPa, \textbf{b}) relative to CMA best tracks. \textbf{c}--\textbf{k}, Time series of forecast (coloured solid lines) and CMA best-track (black dashed lines) \(V_{\max}\) for 2024 TCs initialized at: 00:00 UTC on 21 July for Gaemi (\textbf{c}), 00:00 UTC on 27 August for Shanshan (\textbf{d}), 12:00 UTC on 4 September for Yagi (\textbf{e}), 00:00 UTC on 13 August for Ampil (\textbf{f}), 00:00 UTC on 1 October for Krathon (\textbf{g}), 12:00 UTC on 26 and 29 October for Kong-Rey (\textbf{h}, \textbf{i}), 00:00 UTC on 4 November for Yinxing (\textbf{j}) and 12:00 UTC on 11 November for Man-Yi (\textbf{k}).}
\label{fig:4}
\end{figure}

\subsection*{Representation of inner-core wind structure}

Smaller scalar peak-wind error does not guarantee realistic spatial structure of destructive winds. This distinction is especially important when storm intensity comes from a separate scalar output head rather than gridded wind fields\cite{ref49}. We therefore used ocean-surface wind retrievals from dual-polarization spaceborne SAR onboard the RADARSAT Constellation Mission (RCM; satellites RCM-2 and RCM-3), which penetrate heavy rain without high-wind saturation\cite{ref74,ref75,ref76,ref77}. Selecting the model validity times nearest satellite overpass, we independently evaluated 0.25\ensuremath{^{\circ}} gridded 10~m wind structures for Super Typhoons Yagi (60~h forecast) and Krathon (48~h forecast).

In both Yagi and Krathon (Fig.~5a,b), gridded WN-C winds display a broad, loose circulation around a wide weak-wind centre, and 9~km ECMWF-IFS also markedly underestimates inner-core winds. By contrast, HITS-G resolves a compact closed eyewall, a calm eye, a contracted radius of maximum wind and an asymmetric strong-wind belt in the northern to northeastern sector. Both spatial morphology and wind magnitude agree closely with SAR observations. Note that ERA5new preserves the native wind asymmetry of ERA5 and uses best-track radius-of-maximum-wind information in its radial decay scale, while quadrant wind radii are not explicitly constrained. These results indicate that, with observation-constrained vortex reconstruction and targeted training, a global MLWP model can sustain and evolve asymmetric TC inner-core wind structures during autoregressive forecasts.

\clearpage
Using multiple typhoon SAR overpasses over the western North Pacific during 2024--2025, we resampled SAR winds within 150~km of the storm centre onto the 0.25\ensuremath{^{\circ}} grid. We then paired them point by point with temporally interpolated 18--24~h model wind forecasts (Fig.~5c,d). In severe and super-typhoon wind regimes, ECMWF-IFS, gridded WN-C and conventional MLWP models saturate near 25--30~m~s\ensuremath{^{-1}} and show large systematic negative biases. By contrast, HITS-G extends along the 1:1 line into the super-typhoon wind regime, markedly improving the high-wind distribution and largely eliminating systematic negative bias (mean bias of +0.3~m~s\ensuremath{^{-1}}). Meanwhile, although sharp eyewall wind gradients are sensitive to small positional offsets, HITS-G maintains an overall spatial RMSE comparable to gridded WN-C and ECMWF-IFS and lower than conventional MLWP baselines.

\begin{figure}[!htbp]
\centering
\includegraphics[width=\linewidth,height=.655\textheight,keepaspectratio]{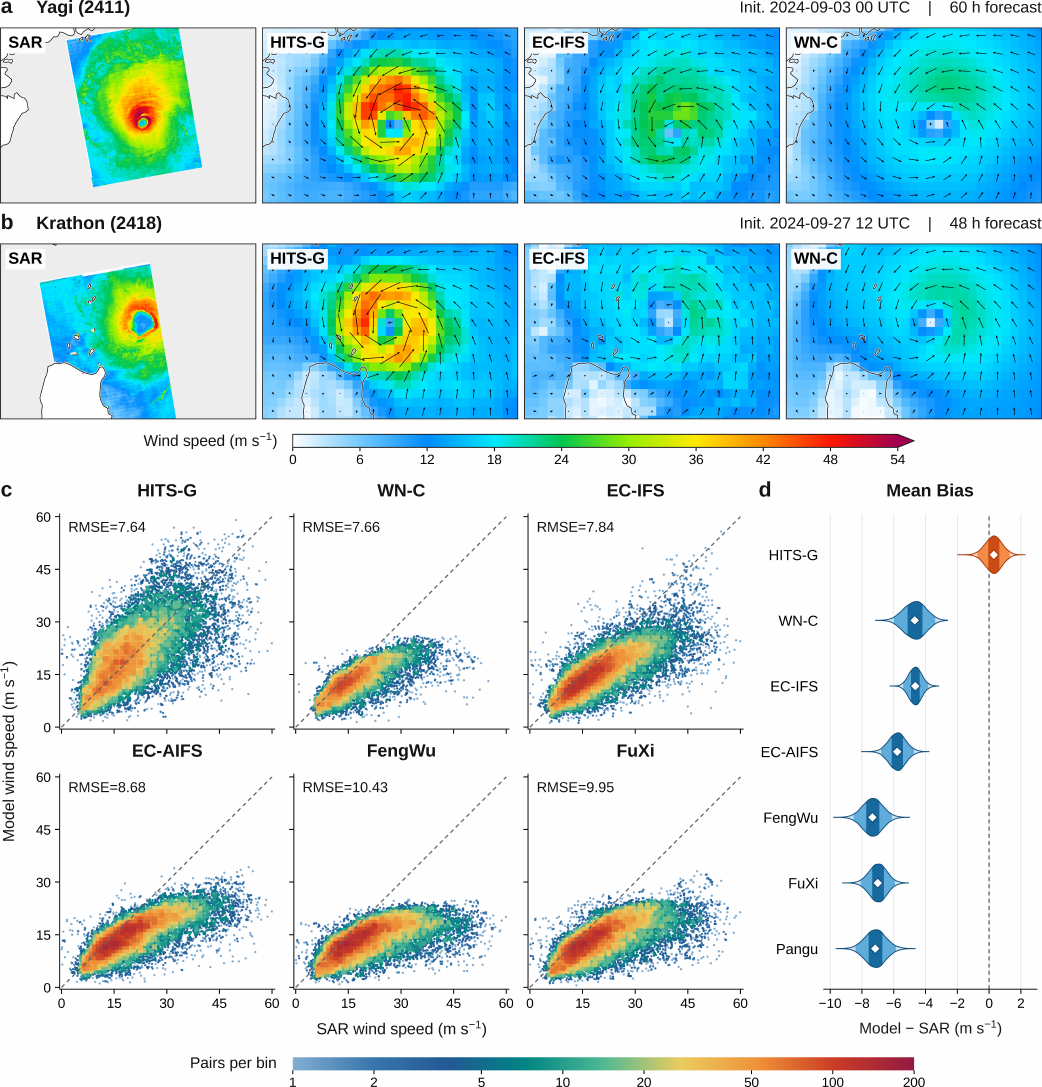}
\captionsetup{font=small}\caption{\textbf{Evaluation of western North Pacific typhoon inner-core 10~m wind forecasts against spaceborne synthetic aperture radar (SAR) observations.} \textbf{a}, RCM-2 SAR wind retrieval for Super Typhoon Yagi (2411) at 10:33 UTC on 5 September 2024 and 60~h forecasts initialized at 00:00 UTC on 3 September 2024 (valid at 12:00 UTC on 5 September 2024). \textbf{b}, RCM-3 SAR wind retrieval for Super Typhoon Krathon (2418) at 10:01 UTC on 29 September 2024 and 48~h forecasts initialized at 12:00 UTC on 27 September 2024 (valid at 12:00 UTC on 29 September 2024). \textbf{c}, Grid-point-paired scatter-density plots of forecast 10~m wind speed versus SAR wind speed within the inner core across 2024--2025 western North Pacific typhoons for HITS-G, WN-C, ECMWF-IFS, ECMWF-AIFS, FengWu and FuXi. Shading indicates paired sample counts per bin, grey dashed lines mark the 1:1 line and top-left values show spatial RMSE (m s\ensuremath{^{-1}}). \textbf{d}, Inner-core 10~m wind speed bias distributions (model minus SAR, m s\ensuremath{^{-1}}) for the six models in \textbf{c} plus PanGu.}
\label{fig:5}
\end{figure}

\section*{Discussion}

Global MLWP models commonly underestimate extreme TC intensities and smooth inner-core structures. Our study shows that this bottleneck can be substantially alleviated without increasing the global 0.25\ensuremath{^{\circ}} grid resolution. We restore consistency between TC intensity and compact vortex structure in training data and increase the multi-step optimization weight of extremes. As a result, HITS-G jointly achieves skilful track forecasts, rapid intensity changes and realistic high-wind inner-core distributions. This finding offers a broader lesson for data-driven weather modelling. Spatial resolution is only one factor governing MLWP capability, and greater attention should be given to whether training datasets preserve key physical couplings such as the link between TC intensity and inner-core vortex structure. As recent predictability studies note, MLWP skill depends fundamentally on training data representing diverse physical processes, requiring not just 'big data' but physically consistent 'better data'\cite{ref57}. From an extreme-event generalization perspective\cite{ref55,ref56}, vortex damping in native ERA5 forces conventional MLWP models into out-of-distribution extrapolation during extreme typhoons. Observation-constrained reconstruction restores intense near-surface wind-pressure states within the training distribution, allowing the model to sustain compact strong vortices on a 0.25\ensuremath{^{\circ}} grid.

Observation-constrained data reconstruction and extreme-focused staged fine-tuning act together in HITS-G. The reconstruction restores realistic near-surface wind-pressure regimes across historical storm samples\cite{ref55,ref57}. Staged multi-step fine-tuning then freezes the pretrained backbone to preserve large-scale circulation and track skill while amplifying inner-core gradients and curbing cumulative dissipation. Our initial-condition ablation experiment further reveals a clear timescale separation. Initial vortex reconstruction mainly governs short-range intensity skill during days 0--2. However, forecasts initialized without reconstruction still generate compact vortices during integration and converge to similar intensity skill at days 3--5 (Supplementary Fig.~3). Medium-range intensity skill beyond 2 days thus arises mainly from learned multi-step vortex evolution rather than passive persistence of initial perturbations, although explicit budget diagnostics are still needed to clarify the internal physical pathways.

Compared with existing approaches, HITS-G bridges the gap between scalar intensity guidance and three-dimensional global state fields. One-way regional downscaling or bias-correction models cannot feed local vortex updates back into the global circulation\cite{ref42,ref43,ref46,ref48}. Meanwhile, WN-C achieves strong track and scalar intensity skill through ensemble averaging and dedicated scalar heads\cite{ref17,ref49}, yet its 0.25\ensuremath{^{\circ}} gridded winds still saturate and underestimate inner-core strong winds. HITS-G substantially improves the high-wind distribution and eliminates systematic negative bias directly within the 0.25\ensuremath{^{\circ}} global state field. Its overall spatial RMSE remains similar to gridded WN-C owing to coarse grid spacing and small displacement penalties. Nevertheless, its realistic wind magnitudes and pressure gradients can provide more suitable forcing for downstream ocean wave and storm surge models\cite{ref52,ref53,ref78}.

Future work can advance along two main directions. First, high-resolution observations such as spaceborne SAR, scatterometers and microwave or infrared soundings\cite{ref74,ref75,ref76,ref77} can be combined with explicit quadrant wind-radii constraints. Together with gradient-wind and thermal-wind balance, these constraints can extend near-surface reconstruction to three-dimensional warm-core vortex structures\cite{ref31,ref32,ref66,ref68} to study vertical alignment and RI. Second, to address predictability limits near nonlinear bifurcations such as RI onset\cite{ref32,ref41}, integrating generative probabilistic ensemble methods\cite{ref17,ref50,ref79} could improve probabilistic warnings of abrupt intensity changes while preserving realistic inner-core wind fields.

\section*{Methods}

\subsection*{Data sources and ERA5 near-surface vortex reconstruction}

{\spaceskip=2.5pt plus 1.5pt minus 1.1pt Adapting scale-separation vortex initialization from operational NWP models\cite{ref66,ref67,ref68} and reanalysis vortex-blending schemes\cite{ref80,ref81}, we combined 6-hourly global 0.25\ensuremath{^{\circ}} ERA5 reanalysis fields\cite{ref9} (1979--2025) with IBTrACS v04r01 best-track data\cite{ref51} to build the global TC archive ERA5new.\par}

At each active-TC time, the native ERA5 MSLP minimum within 250~km of the best-track centre is fixed as the reconstruction centre \(\mathbf{x}_{\mathrm{c}}\). This 250~km search radius reflects typical ERA5 tracking offsets\cite{ref59,ref60,ref61} and prevents horizontal phase shifts relative to the upper-level vortex. Let \(\mathbf{x}\) denote a spherical grid coordinate vector and \(\mathbf{V}_0(\mathbf{x})\) denote the native 10~m horizontal wind vector (m s\ensuremath{^{-1}}). We isolate the vortex-scale 10~m wind perturbation \(\mathbf{V}'(\mathbf{x})\) using a two-dimensional isotropic Gaussian spatial smoothing operator:
\begin{equation}\label{eq:1}
  \mathbf{V}'(\mathbf{x}) = G_{0.8\,\mathrm{grid}}\mathbf{V}_0(\mathbf{x}) - G_{180\,\mathrm{km}}\mathbf{V}_0(\mathbf{x}),
\end{equation}

\noindent where \(G_{\sigma}\) is parameterized by filter standard deviation \(\sigma\). Following two-scale vortex separation\cite{ref66,ref67,ref68}, \(\sigma=0.8\,\mathrm{grid}\) filters grid-scale noise and \(\sigma=180\,\mathrm{km}\) extracts the outer environmental flow. We then apply a radial gain to \(\mathbf{V}'(\mathbf{x})\) to reconstruct the 10~m wind vector \(\mathbf{V}^{*}(\mathbf{x})\) at grid point \(\mathbf{x}\):
\begin{equation}\label{eq:2}
  \mathbf{V}^{*}(\mathbf{x}) = \mathbf{V}_0(\mathbf{x}) + g\exp\!\left(\frac{-r^2}{2\sigma_v^2}\right)T(r;R)\mathbf{V}'(\mathbf{x}),
\end{equation}

\noindent where \(g\) is a dimensionless scalar gain factor, \(\exp(\cdot)\) is the exponential function and \(r=\lVert\mathbf{x}-\mathbf{x}_{\mathrm{c}}\rVert\) is the great-circle radial distance (km) from \(\mathbf{x}_{\mathrm{c}}\) (\(\lVert\cdot\rVert\) denotes great-circle distance). The quintic transition function \(T(r;R)\) equals 1 for \(r\leq 0.65R\) and decays smoothly to 0 with zero first and second derivatives at the outer boundary radius \(R\). Here \(R\) is set to the best-track radius of the outermost closed isobar (ROCI) and reduced when adjacent TCs approach. The radial wind-decay scale \(\sigma_v\) (km) is the maximum of the ERA5 azimuthal-mean radius of maximum wind (RMW), best-track RMW and twice the grid spacing (capped at \(0.65R\)). These radial thresholds ensure grid-resolvable inner cores and smooth outer blending\cite{ref66,ref68,ref80}. We solve numerically for \(g\) within \(g\in[-1,64]\) (permitting minor damping or bounded amplification) to match the best-track target wind \(V_{\max}^{\mathrm{BT}}\):
\begin{equation}\label{eq:3}
  \max_{r<R}\,\lVert \mathbf{V}^{*}(\mathbf{x})\rVert_2 = V_{\max}^{\mathrm{BT}},
\end{equation}

\noindent where \(\max_{r<R}\) is the spatial maximum within \(r<R\), \(\lVert \mathbf{V}^{*}(\mathbf{x})\rVert_2\) is the Euclidean norm of \(\mathbf{V}^{*}(\mathbf{x})\), and superscript BT and subscript max denote best track and inner-core maximum, respectively. Around the same centre \(\mathbf{x}_{\mathrm{c}}\), we independently reconstruct MSLP \(p^{*}(\mathbf{x})\) (hPa):
\begin{equation}\label{eq:4}
  p^{*}(\mathbf{x}) = p_0(\mathbf{x}) + A_p\exp\!\left(\frac{-r^2}{2\sigma_p^2}\right)T(r;R),
\end{equation}

\noindent where \(p_0(\mathbf{x})\) is the native MSLP at \(\mathbf{x}\), and \(A_p=p_{\min}^{\mathrm{BT}}-p_0(\mathbf{x}_{\mathrm{c}})\) is the difference between the best-track minimum central pressure \(p_{\min}^{\mathrm{BT}}\) (subscript min denotes minimum) and the native central pressure \(p_0(\mathbf{x}_{\mathrm{c}})\). The radial pressure-decay scale \(\sigma_p\) (km) is set by the half-width radius of the native pressure deficit. Reconstruction is applied only when valid target intensities exist, leaving all upper-air levels and grid points outside \(R\) unchanged.

\subsection*{Dataset partitioning and model architecture}

We use 1979--2022 ERA5new data for training and 2023 data for validation and checkpoint selection. Independent 2024--2025 tests are initialized from operational ECMWF-IFS high-resolution (HRES) analysis fields (f0) after near-surface vortex reconstruction using real-time CMA operational typhoon advisories (World Meteorological Organization [WMO] bulletin header BABJ). Model architecture and training hyperparameters are listed in Supplementary Table~1.

HITS-G is a deterministic spherical GNN and Transformer global MLWP model with about 0.18 billion trainable parameters (Fig.~6a). At each 6~h step, the neural operator \(\mathcal{F}_{\theta}\) with trainable weights \(\theta\) takes two consecutive normalized global state tensors, \(\mathbf{X}_{t-6}\) at time \(t-6\,\mathrm{h}\) and \(\mathbf{X}_{t}\) at time \(t\) (in hours). Each state tensor contains 69 channels, comprising geopotential \(z\), temperature \(T\), specific humidity \(q\), zonal wind \(u\) and meridional wind \(v\) across 13 pressure levels, plus surface T2m, U10, V10 and MSLP.

Each prognostic variable is standardized per channel using its training mean and standard deviation. The inputs are concatenated with a static conditioning tensor \(\mathbf{S}\) (surface geopotential, land-sea mask and unit spherical node coordinates). We also append a temporal feature tensor \(\mathbf{T}_{t+6}\) encoding seasonal and local diurnal harmonics at target time \(t+6\,\mathrm{h}\).

The model uses a resolution-decoupled grid-to-mesh-to-grid encoder, processor and decoder architecture\cite{ref12,ref50,ref82}. The GNN encoder projects and aggregates latitude-longitude grid features onto a multi-refined icosahedral spherical mesh. The processor comprises 24 Graph Transformer layers (hidden dimension 768 and 6 attention heads) that perform local graph-neighbourhood self-attention on the spherical mesh, avoiding polar singularities and meridian seam artefacts.

The GNN decoder aggregates messages from enclosing mesh triangle vertices, fuses them with encoder grid features via a grid skip connection, and outputs 69-channel state increments. A residual update in single-precision 32-bit floating-point (FP32) arithmetic yields the predicted normalized state \(\widehat{\mathbf{X}}_{t+6}\) (circumflex '\textasciicircum{}' denotes prediction) at \(t+6\,\mathrm{h}\):
\begin{equation}\label{eq:5}
  \widehat{\mathbf{X}}_{t+6} = \mathbf{X}_{t} + \mathcal{F}_{\theta}\!\left([\mathbf{X}_{t-6}, \mathbf{X}_{t}], \mathbf{S}, \mathbf{T}_{t+6}\right),
\end{equation}

\noindent where \([\mathbf{X}_{t-6}, \mathbf{X}_{t}]\) denotes channel-wise concatenation of \(\mathbf{X}_{t-6}\) and \(\mathbf{X}_{t}\). Sliding the two-time input window forward for 20 autoregressive steps produces a 5-day global forecast.

\subsection*{Training objective and multi-step autoregressive fine-tuning}

For channel \(c\in\{1,\ldots,C\}\) (\(C=69\)) and horizontal grid point \((i,j)\), \(i\) indexes latitude bands and \(j\) indexes the \(N_{\mathrm{lon}}\) longitude points per band. The dimensionless forecast error scaled by the per-channel single-step difference standard deviation is \(e_{c,i,j}=\hat{X}_{c,i,j}-X_{c,i,j}\), where \(\hat{X}_{c,i,j}\) and \(X_{c,i,j}\) denote the scaled predicted and target values. Let \(a_i\) denote the latitude-band area weight (normalized to unit mean) and \(w_c\) denote the pressure-weighted channel weight\cite{ref12,ref50} (Supplementary Table~1). The global loss \(\mathcal{L}_{\mathrm{global}}\) is defined as the weighted global mean squared error (MSE):
\begin{equation}\label{eq:6}
  \mathcal{L}_{\mathrm{global}} = \frac{1}{\sum_{c=1}^{C} w_c}\sum_{c=1}^{C} w_c\left(\frac{1}{N_{\mathrm{lon}}\sum_i a_i}\sum_{i,j} a_i e_{c,i,j}^{2}\right).
\end{equation}

To strengthen inner-core gradients, we define a local vortex loss \(\mathcal{L}_{\mathrm{TC}}\) around each active TC \(m\in\{1,\ldots,M_t\}\), where \(M_t\) is the global active-TC count at validity time \(t\). The loss is averaged over a circular neighbourhood \(\Omega_m\) containing \(\lvert\Omega_m\rvert\) grid points on the near-surface channel set \(\mathcal{C}_{\mathrm{TC}}=\{\mathrm{U10},\mathrm{V10},\mathrm{MSLP}\}\) with weights \(\tilde{w}_c\):
\begin{equation}\label{eq:7}
  \mathcal{L}_{\mathrm{TC}} = \frac{1}{M_t}\sum_{m=1}^{M_t}\frac{1}{\lvert\Omega_m\rvert}\sum_{(i,j)\in\Omega_m}\sum_{c\in\mathcal{C}_{\mathrm{TC}}}\tilde{w}_c e_{c,i,j}^{2},
\end{equation}

When no active TCs are present (\(M_t=0\)), we set \(\mathcal{L}_{\mathrm{TC}}=0\). Over \(K\) unrolled 6~h autoregressive (AR) steps indexed by \(k\in\{1,\ldots,K\}\) (lead time \(6k\,\mathrm{h}\), with h denoting hours), the composite multi-step objective \(\mathcal{L}\) is:
\begin{equation}\label{eq:8}
  \mathcal{L} = \frac{1}{K}\sum_{k=1}^{K}\left(\mathcal{L}_{\mathrm{global}}^{(6k\,\mathrm{h})} + \lambda_{\mathrm{TC}} \mathcal{L}_{\mathrm{TC}}^{(6k\,\mathrm{h})}\right).
\end{equation}

\noindent where \(\mathcal{L}_{\mathrm{global}}^{(6k\,\mathrm{h})}\) and \(\mathcal{L}_{\mathrm{TC}}^{(6k\,\mathrm{h})}\) are the global and local losses at step \(k\), and \(\lambda_{\mathrm{TC}}\) is the dimensionless local-loss weight.

Phase 1 performs two-stage single-step global pretraining from scratch (\(K=1, \lambda_{\mathrm{TC}}=0\); Fig.~6b,c). The model is trained for 400,000 steps on a 1\ensuremath{^{\circ}} global grid (12~h step) and then transferred to the 0.25\ensuremath{^{\circ}} global grid (6~h step) for 100,000 steps.

Phase 2 conducts four-stage progressive multi-step fine-tuning under equation~\eqref{eq:8} (Fig.~6d). We first train for 1 epoch each from two- to eight-step rollouts (AR2--AR8, \(\lambda_{\mathrm{TC}}=0\)) on all-weather samples to stabilize multi-step integration. We then run four-step rollouts (AR4, \(K\) = 4) on active TCs (2 epochs, \(\lambda_{\mathrm{TC}}\) = 0.5) and strong TCs (4 epochs, \(\lambda_{\mathrm{TC}}\) = 0.75). Finally, we train for 8 epochs on RI samples with 24~h wind increases \ensuremath{\geq} 30~kt (AR4, \(K\) = 4, \(\lambda_{\mathrm{TC}}\) = 1).

During the three TC-focused AR4 stages, we freeze the pretrained GNN and Transformer backbone as well as upper-air and temperature output parameters. Only near-surface wind and pressure (U10, V10 and MSLP) decoder output parameters are updated, while keeping the frozen backbone in the differentiable rollout graph so updated surface states feed into subsequent steps. The two phases took about 20 days and 10 days on 16 NVIDIA H200 graphics processing units (GPUs; Supplementary Table~1).

\begin{figure}[!htbp]
\centering
\includegraphics[width=\linewidth,height=.74\textheight,keepaspectratio]{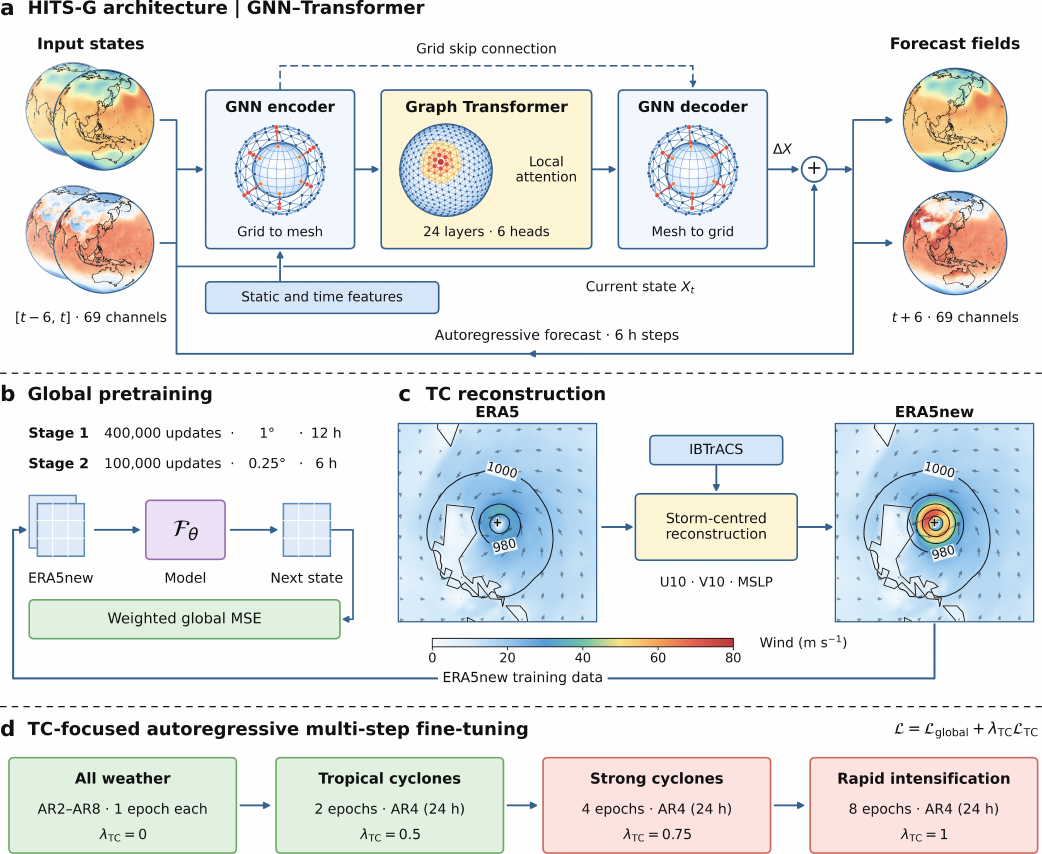}
\caption{\textbf{HITS-G model architecture, typhoon reconstruction and multi-stage training pipeline.} \textbf{a}, Spherical GNN and Transformer forecasting architecture of HITS-G. \textbf{b}, Two-stage global pretraining pipeline. \textbf{c}, IBTrACS-guided storm-centred TC reconstruction illustrated for Super Typhoon Mangkhut at 12:00 UTC on 14 September 2018, reconstructing ERA5 10~m winds (U10, V10) and MSLP to generate ERA5new training data. Shading denotes 10~m wind speed (m s\ensuremath{^{-1}}), arrows show surface wind vectors, black lines are MSLP contours (hPa) and crosses mark the storm centre. \textbf{d}, TC-focused multi-step autoregressive fine-tuning scheme.}
\label{fig:6}
\end{figure}

\subsection*{Vortex tracking and forecast verification}

We use a lightweight Transformer-based tracker trained on local reconstructed vortex fields spanning 1979--2022 to extract cyclone position, \(V_{\max}\) and central pressure from HITS-G forecasts. Compared with a conventional objective tracker based on 850~hPa relative vorticity and MSLP extrema\cite{ref11,ref12,ref23}, both yield consistent track errors while the learned tracker reduces intensity extraction errors (Supplementary Fig.~2).

TC track error \(D_{\mathrm{track}}\) (km) is calculated as the spherical distance between the forecast centre \((\phi_f,\lambda_f)\) and observed centre \((\phi_o,\lambda_o)\):
\begin{equation}\label{eq:9}
  D_{\mathrm{track}} = R_E\arccos\!\left[\sin\phi_f\sin\phi_o + \cos\phi_f\cos\phi_o\cos(\lambda_f-\lambda_o)\right]
\end{equation}

\noindent Here \(R_E=6{,}371\,\mathrm{km}\) is the mean Earth radius (subscript E denotes Earth), and \(\sin\), \(\cos\) and \(\arccos\) are trigonometric functions. Angles \(\phi_f\), \(\phi_o\) and \(\lambda_f\), \(\lambda_o\) are latitudes and longitudes in radians, with subscripts f and o denoting forecast and observation. For scalar intensity metric \(I\) (\(V_{\max}\) or minimum central pressure) across \(N\) matched samples indexed by \(n\in\{1,\ldots,N\}\), the mean absolute error \(\mathrm{MAE}_{I}\) is:
\begin{equation}\label{eq:10}
  \mathrm{MAE}_{I} = \frac{1}{N}\sum_{n=1}^{N}\lvert\hat{I}_n-I_n\rvert
\end{equation}

\noindent where \(\hat{I}_n\) and \(I_n\) are the forecast and observed values for sample \(n\), and \(\lvert\cdot\rvert\) denotes absolute value. RI events are defined by a 24~h wind increase \ensuremath{\geq} 30~kt or central pressure drop \ensuremath{\geq} 30~hPa, and RW events use the same thresholds with opposite sign. From hits \(H\), false alarms \(F\) and misses \(M\), we compute the critical success index \(\mathrm{CSI}\):
\begin{equation}\label{eq:11}
  \mathrm{CSI} = \frac{H}{H+F+M}
\end{equation}

\clearpage
Large-scale forecasts across January, April, July and October 2024 are verified against ERA5new over grid points \((i,j)\) (latitude index \(i\), longitude index \(j\)). Using latitude weights \(a_i=\cos\phi_i\) (where \(\phi_i\) is the latitude of row \(i\)), we compute global and tropical (20\ensuremath{^{\circ}} S--20\ensuremath{^{\circ}} N) \(\mathrm{ACC}\) and \(\mathrm{RMSE}\):
\begin{equation}\label{eq:12}
  \mathrm{ACC} = \frac{\sum_{i,j} a_i\,\hat{A}_{i,j}\,A_{i,j}}{\sqrt{\sum_{i,j} a_i\,\hat{A}_{i,j}^{2}\,\sum_{i,j} a_i\,A_{i,j}^{2}}}
\end{equation}
\begin{equation}\label{eq:13}
  \mathrm{RMSE} = \sqrt{\frac{\sum_{i,j} a_i\left(\hat{X}_{i,j}-X_{i,j}\right)^2}{\sum_{i,j} a_i}}
\end{equation}

\noindent where \(\hat{X}_{i,j}\) and \(X_{i,j}\) are the physical forecast and reference values at \((i,j)\), and \(\hat{A}_{i,j}\) and \(A_{i,j}\) are the corresponding anomalies relative to climatology.

\section*{Data availability}

ERA5 reanalysis data are available from the Copernicus Climate Change Service Climate Data Store (\url{https://cds.climate.copernicus.eu/}). The National Centers for Environmental Information (NCEI) of the National Oceanic and Atmospheric Administration (NOAA) provides the IBTrACS v04r01 dataset (\url{https://www.ncei.noaa.gov/products/international-best-track-archive}). ECMWF provides operational ECMWF-IFS outputs (including 0~h analyses) and ECMWF-AIFS forecasts through its data portal (\url{https://www.ecmwf.int/en/forecasts/datasets}). Operational BABJ typhoon advisories used for initial vortex reconstruction are published by the CMA National Meteorological Center (\url{https://www.nmc.cn/publish/typhoon/message.html}). Best-track records for forecast verification are provided by the CMA Tropical Cyclone Data Center (\url{https://tcdata.typhoon.org.cn/}). Operational WN-C forecasts are available from Google DeepMind\cite{ref49,ref50}. Spaceborne RCM-2 and RCM-3 SAR wind retrievals are accessible via the NOAA National Environmental Satellite, Data, and Information Service (NESDIS) Center for Satellite Applications and Research (STAR) and the French Research Institute for Exploitation of the Sea (IFREMER) CyclObs archive (\url{https://cyclobs.ifremer.fr/}).

\section*{Code availability}

The near-surface vortex reconstruction scripts, HITS-G model and training code, trained model weights and forecast verification scripts are available from the corresponding author upon reasonable request for academic research.

% --- References ---

% --- Declarations ---
\section*{Acknowledgements}

This work was supported by the National Natural Science Foundation of China (grant nos. 42405153 and 42450163), the Guangxi Key Research and Development Program (grant no. FN2600640346) and CMA. We thank the CMA National Meteorological Center for operational BABJ typhoon advisories, the CMA Tropical Cyclone Data Center for best-track datasets, ECMWF for ERA5 reanalysis data and ECMWF-IFS and ECMWF-AIFS forecasts, NOAA/NCEI for the IBTrACS dataset and Google DeepMind for WN-C forecasts. We also thank the Canadian Space Agency (CSA), NOAA/NESDIS/STAR and IFREMER CyclObs for providing RCM spaceborne SAR wind retrieval products.

\section*{Author contributions}

Z.N., W.H. and B.Q. conceived the study and designed the HITS-G architecture and training framework. Z.N. developed the ERA5new near-surface vortex reconstruction algorithm, implemented and trained HITS-G, and conducted the forecast evaluations. Z.H., H.S., X.H. and R.H. contributed to data engineering, tracker implementation and multi-model forecast processing. W.H. and Y.S. contributed to baseline model comparisons and spaceborne SAR wind-structure diagnostics. Z.W. and M.M. provided guidance on multi-scale TC dynamics, predictability theory and physical interpretation. Z.N. and W.H. wrote the initial draft, and all authors discussed the results and revised the manuscript.

\section*{Competing interests}

The authors declare no competing interests.

% --- Supplement ---
\clearpage
\section*{Supplementary Information}
\setcounter{figure}{0}
\renewcommand*{\theHfigure}{S\arabic{figure}}
\captionsetup{hypcap=false}
\captionsetup[figure]{name=Supplementary Figure,font=small}
\captionsetup[table]{name=Supplementary Table,position=top}
\noindent\begin{minipage}{\linewidth}
\captionof{table}{\textbf{Architectural specifications and training hyperparameters of HITS-G.}}
\label{tab:S1}
\centering
\fontsize{9}{10.5}\selectfont
\setlength{\tabcolsep}{4pt}
\renewcommand{\arraystretch}{1}
\begin{tabularx}{\linewidth}{@{}>{\raggedright\arraybackslash}p{0.152\linewidth}>{\raggedright\arraybackslash}p{0.192\linewidth}>{\raggedright\arraybackslash}X@{}}
\toprule
\textbf{Category} & \textbf{Module / parameter} & \textbf{Specification} \\
\midrule
Grid and inputs & Horizontal grid and time step &
Pretraining stage 1: \(1^\circ \times 1^\circ\) global latitude-longitude grid (\(181 \times 360\)), integration step \(\Delta t = 12\)~h; pretraining stage 2, fine-tuning and inference: \(0.25^\circ \times 0.25^\circ\) global latitude-longitude grid (\(721 \times 1{,}440\)), autoregressive step \(\Delta t = 6\)~h \\
\addlinespace[0.42em]
Grid and inputs & Prognostic state channels (69 per step) &
Two-step input \([t - \Delta t, t]\) (where \(t\) is current step time): 5 upper-air variables (geopotential \(z\), temperature \(T\), specific humidity \(q\), zonal wind \(u\), meridional wind \(v\)) \(\times\) 13 isobaric levels (50--1,000~hPa) \(+\) 4 surface variables (T2m, U10, V10, MSLP) \\
\addlinespace[0.42em]
Grid and inputs & Static and temporal conditioning &
2 static surface fields (surface geopotential, land-sea mask) \(+\) 3 unit spherical node coordinates (\(\sin\varphi\), \(\sin\lambda\), \(\cos\lambda\), where \(\varphi\) is latitude and \(\lambda\) is longitude) \(+\) 4 annual seasonal and local solar diurnal harmonic components \\
\midrule
Backbone (\(\sim\!0.18\)B parameters) & Total trainable parameters &
179,736,133 (\(\sim\!0.18\) billion; learnable network weights shared across horizontal grid resolutions) \\
\addlinespace[0.42em]
Backbone (\(\sim\!0.18\)B parameters) & Spherical GNN encoder and decoder &
Refined icosahedral spherical mesh (level-5 refinement with 10,242 nodes at \(1^\circ\); level-6 refinement with 40,962 nodes at \(0.25^\circ\)); grid-to-mesh GNN encoder (hidden dimension \(D = 768\), edge feature width 32), mesh-to-grid GNN decoder with grid skip connection, and 2-layer multilayer perceptron (MLP) output head (\(768 \to 768 \to 69\)) \\
\addlinespace[0.42em]
Backbone (\(\sim\!0.18\)B parameters) & Graph Transformer processor &
24 pre-layer-normalized Graph Transformer blocks, hidden dimension \(D = 768\), 6 attention heads (head dimension 128), MLP hidden width 3,072 with Gaussian error linear unit (GELU) activation, exact \(k\)-hop local spherical-mesh self-attention (\(k = 16\) hops at \(1^\circ\), \(k = 32\) hops at \(0.25^\circ\)) \\
\midrule
Dataset partitioning & Archive and temporal split &
ERA5new (1979--2025) spans 4,627 TCs and 105,491 6-hourly storm snapshots; 1979--2022 for training, 2023 for validation; 2024--2025 out-of-sample testing initialized from operational ECMWF-IFS HRES analyses at \(t - 6\)~h and \(t\) reconstructed with real-time BABJ advisories \\
\midrule
Phase 1: global pretraining & Two-stage resolution schedule &
Minimize weighted global MSE (\(\mathcal{L}_{\mathrm{global}}\)) on 1979--2022 ERA5new: stage 1 updates 400,000 steps on \(1^\circ\) grid (12~h step); stage 2 transfers to \(0.25^\circ\) grid (6~h step) for 100,000 steps \\
\addlinespace[0.42em]
Phase 1: global pretraining & Optimizer and learning-rate schedule &
AdamW optimizer (first- and second-moment decay rates \(\beta_1 = 0.9\), \(\beta_2 = 0.999\), weight decay \(= 0.1\), gradient clipping \(= 1.0\)), global batch size 64; 1,000-step linear warm-up to peak learning rates of \(8 \times 10^{-4}\) (stage 1) and \(8 \times 10^{-5}\) (stage 2) followed by cosine annealing \\
\midrule
Training objective & Global and local loss weights &
Upper-air (\(z\), \(T\), \(q\), \(u\), \(v\)) channel weights: \((0.5, 1.0, 1.0, 1.0, 1.0) \times (p / \sum p)\) (where \(p\) is isobaric pressure and \(\sum p\) sums across all 13 levels); surface (T2m, U10, V10, MSLP) weights: \((1.0, 0.1, 0.1, 0.1)\); multi-step composite loss \(\mathcal{L} = \mathcal{L}_{\mathrm{global}} + \lambda_{\mathrm{TC}}\mathcal{L}_{\mathrm{TC}}\) (with \(\mathcal{L}_{\mathrm{TC}}\) acting on U10, V10, MSLP) \\
\midrule
Phase 2: multi-step fine-tuning & Progressive curriculum and freezing &
All-weather (AR2--AR8, 1 epoch each, \(\lambda_{\mathrm{TC}} = 0\), peak learning rate \(8 \times 10^{-6}\) to \(8 \times 10^{-7}\), full-model updates) \(\to\) active TCs (2 epochs, AR4 [24~h], \(\lambda_{\mathrm{TC}} = 0.5\)) \(\to\) strong TCs (4 epochs, AR4, \(\lambda_{\mathrm{TC}} = 0.75\)) \(\to\) RI sequences (8 epochs, AR4, \(\lambda_{\mathrm{TC}} = 1\)); last three TC stages freeze GNN and Transformer backbone and upper-air/temperature outputs, updating only near-surface U10, V10 and MSLP decoder parameters with differentiable autoregressive feedback (distributed data parallel \(+\) activation checkpointing) \\
\midrule
Computational resources & Hardware and wall-clock time &
\(16 \times\) NVIDIA H200 (141 gigabytes [GB] memory) GPUs, brain floating-point 16-bit (BF16) and FP32 mixed precision; \(\sim\!20\) days for Phase 1 global pretraining and \(\sim\!10\) days for Phase 2 multi-step autoregressive fine-tuning \\
\bottomrule
\end{tabularx}

\end{minipage}\par
\setlength{\parindent}{0pt}
\clearpage
\begin{minipage}{\linewidth}
\centering
\includegraphics[width=\linewidth,height=.45\textheight,keepaspectratio]{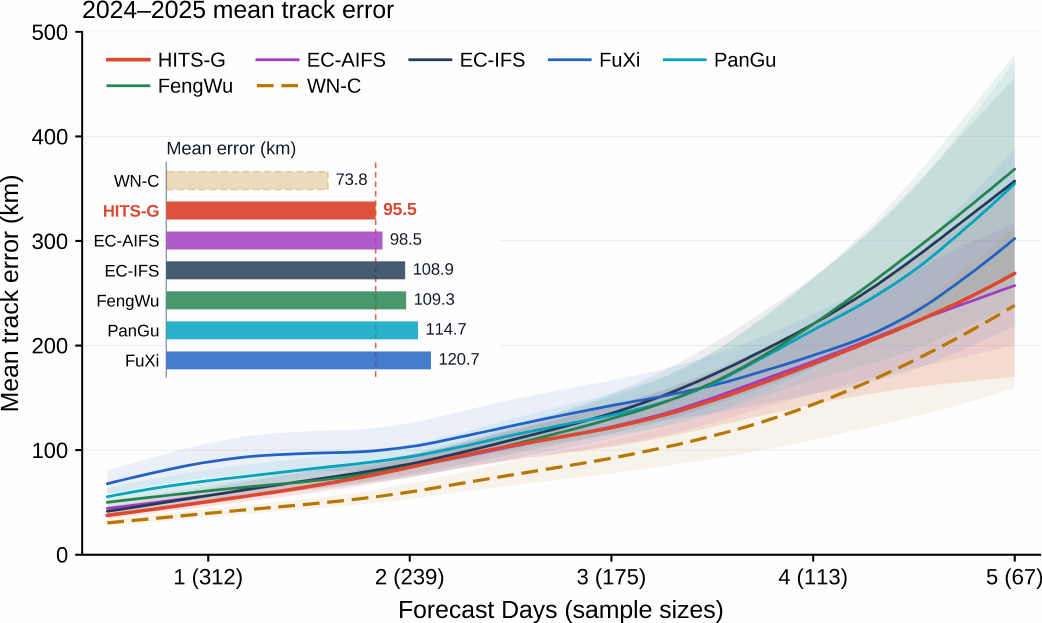}
\captionof{figure}{\textbf{Homogeneous mean track forecast error across 2024--2025 western North Pacific tropical cyclones.} Mean track error (km; shading shows 95\% confidence intervals and numbers in parentheses indicate sample sizes) from 6 to 120~h verified against CMA best tracks. Solid lines denote the six deterministic models (HITS-G, ECMWF-AIFS, ECMWF-IFS, FuXi, PanGu and FengWu), and the gold dashed line denotes the WN-C ensemble mean. The inset bar chart shows overall mean track error across all lead times.}
\label{fig:S1}
\end{minipage}\par

\vfill
\begin{minipage}{\linewidth}
\centering
\includegraphics[width=\linewidth,height=.20\textheight,keepaspectratio]{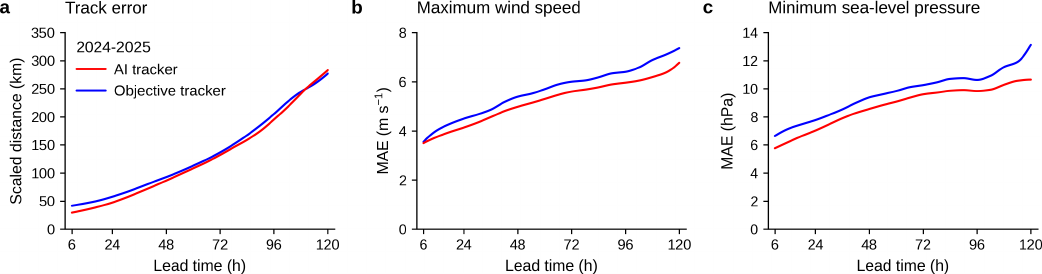}
\captionof{figure}{\textbf{Comparison of learned artificial intelligence (AI) and conventional objective vortex trackers on HITS-G forecasts.} Verification against CMA best tracks across 6--120~h lead times for 2024--2025 western North Pacific TCs. \textbf{a}, Mean track error (km). \textbf{b}, \textbf{c}, MAE of \(V_{\max}\) (m s\ensuremath{^{-1}}, \textbf{b}) and minimum sea-level pressure (MSLP, hPa, \textbf{c}). Red and blue curves denote the learned AI tracker and conventional objective tracker, respectively.}
\label{fig:S2}
\end{minipage}\par

\clearpage
\begin{minipage}{\linewidth}
\centering
\includegraphics[width=\linewidth,height=.20\textheight,keepaspectratio]{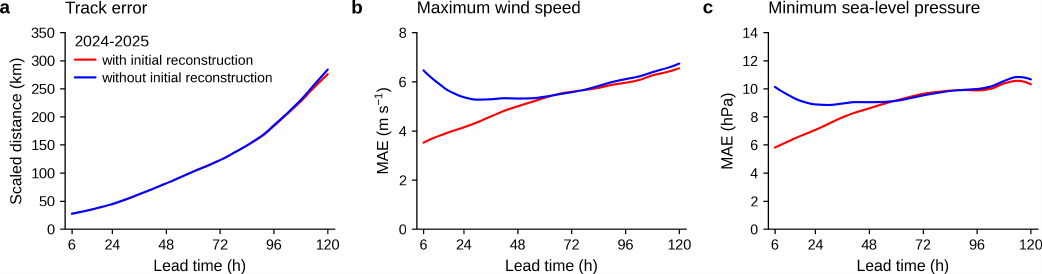}
\captionof{figure}{\textbf{Impact of initial near-surface vortex reconstruction on HITS-G track and intensity forecasts.} Verification against CMA best tracks across 6--120~h lead times for 2024--2025 western North Pacific TCs. \textbf{a}, Mean track error (km). \textbf{b}, \textbf{c}, MAE of \(V_{\max}\) (m s\ensuremath{^{-1}}, \textbf{b}) and minimum sea-level pressure (MSLP, hPa, \textbf{c}). Red and blue curves denote HITS-G forecasts initialized with and without near-surface vortex reconstruction, respectively.}
\label{fig:S3}
\end{minipage}\par

\vfill
\begin{minipage}{\linewidth}
\centering
\includegraphics[width=\linewidth,height=.49\textheight,keepaspectratio]{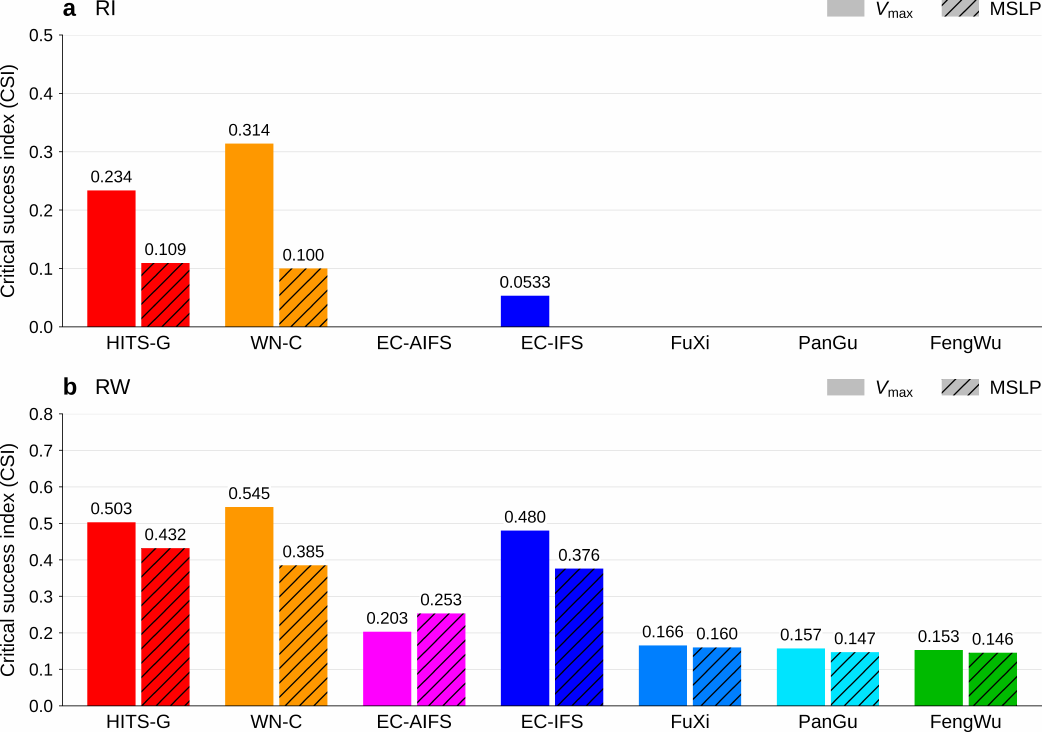}
\captionof{figure}{\textbf{Rapid intensification (RI) and rapid weakening (RW) forecast skill for 2024--2025 western North Pacific tropical cyclones.} \textbf{a}, Critical success index (CSI) for RI events. \textbf{b}, CSI for RW events. Solid bars show scores based on 24~h \(V_{\max}\) changes, and hatched bars show scores based on 24~h central pressure (MSLP) changes. RI thresholds are a 24~h wind increase of at least 30~kt or pressure drop of at least 30~hPa; RW uses the same magnitudes with opposite sign.}
\label{fig:S4}
\end{minipage}\par

\clearpage
\begin{minipage}{\linewidth}
\centering
\includegraphics[width=\linewidth,height=.85\textheight,keepaspectratio]{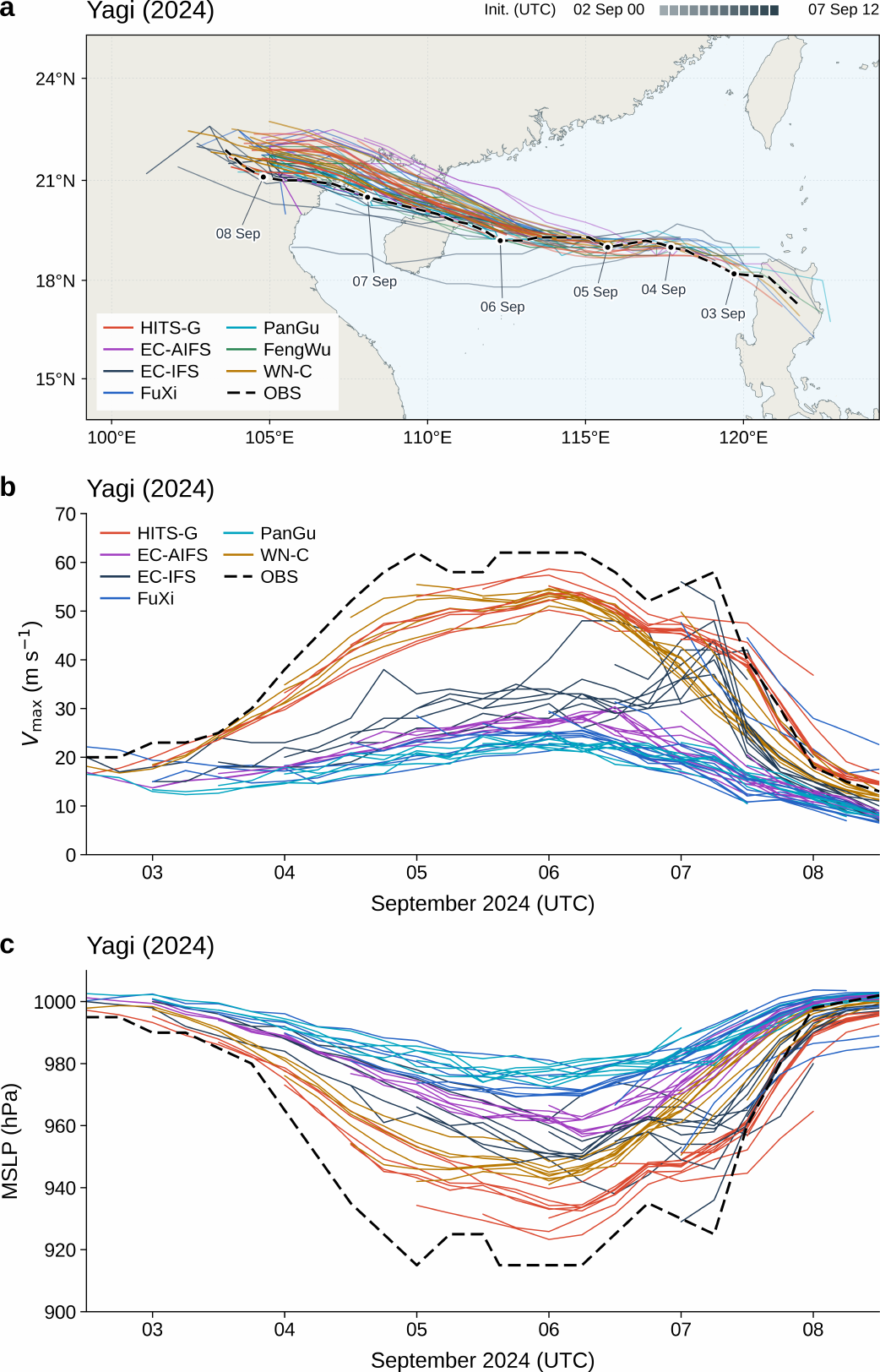}
\captionof{figure}{\textbf{Sequential track and intensity forecasts for Super Typhoon Yagi in September 2024.} \textbf{a}--\textbf{c}, Forecast tracks (\textbf{a}), \(V_{\max}\) (m s\ensuremath{^{-1}}, \textbf{b}) and minimum sea-level pressure (MSLP, hPa, \textbf{c}) from 2 to 8 September 2024. Each coloured curve represents an independent initialization and the black dashed curve denotes CMA best tracks, comparing HITS-G (red), ECMWF-AIFS (purple), ECMWF-IFS (dark blue), FuXi (blue), PanGu (cyan) and WN-C (ochre).}
\label{fig:S5}
\end{minipage}\par

\clearpage
\begin{minipage}{\linewidth}
\centering
\includegraphics[width=\linewidth,height=.85\textheight,keepaspectratio]{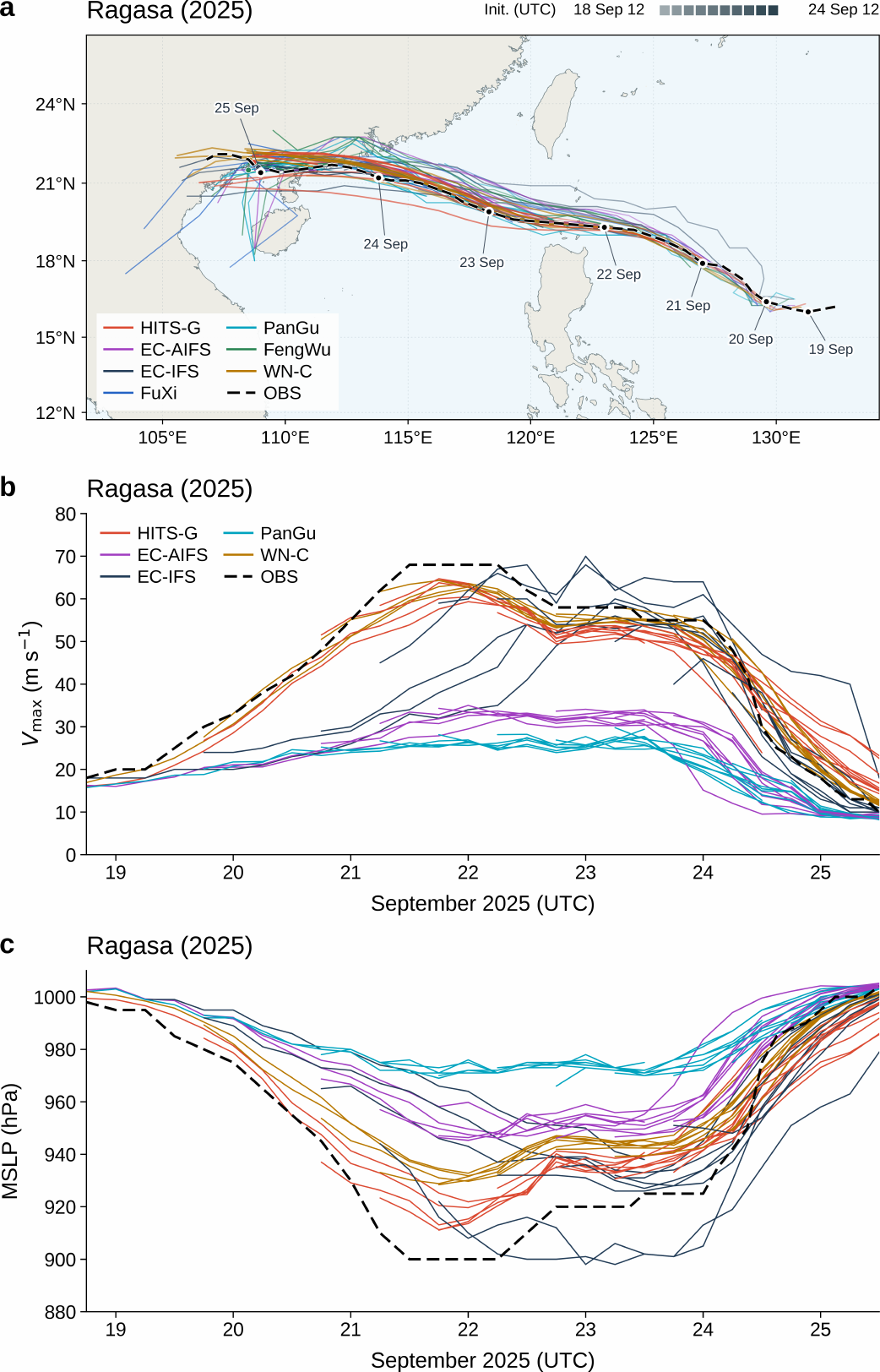}
\captionof{figure}{\textbf{Sequential track and intensity forecasts for Super Typhoon Ragasa in September 2025.} \textbf{a}--\textbf{c}, Forecast tracks (\textbf{a}), \(V_{\max}\) (m s\ensuremath{^{-1}}, \textbf{b}) and minimum sea-level pressure (MSLP, hPa, \textbf{c}) from 19 to 25 September 2025. Each coloured curve represents an independent initialization and the black dashed curve denotes CMA best tracks, comparing HITS-G (red), ECMWF-AIFS (purple), ECMWF-IFS (dark blue), FuXi (blue), PanGu (cyan) and WN-C (ochre).}
\label{fig:S6}
\end{minipage}\par


\begin{thebibliography}{82}
\setlength{\itemsep}{0pt}
\setlength{\parskip}{2.4pt plus 1pt minus 1pt}

\bibitem{ref1} Emanuel, K. Tropical cyclones. \textit{Annu. Rev. Earth Planet. Sci.} \textbf{31}, 75--104 (2003).

\bibitem{ref2} Mendelsohn, R., Emanuel, K., Chonabayashi, S. \& Bakkensen, L. The impact of climate change on global tropical cyclone damage. \textit{Nat. Clim. Change} \textbf{2}, 205--209 (2012).

\bibitem{ref3} Bhatia, K. T. et al. Recent increases in tropical cyclone intensification rates. \textit{Nat. Commun.} \textbf{10}, 635 (2019).

\bibitem{ref4} Kossin, J. P., Knapp, K. R., Olander, T. L. \& Velden, C. S. Global increase in major tropical cyclone exceedance probability over the past four decades. \textit{Proc. Natl Acad. Sci. USA} \textbf{117}, 11975--11980 (2020).

\bibitem{ref5} Kaplan, J. \& DeMaria, M. Large-scale characteristics of rapidly intensifying tropical cyclones in the North Atlantic basin. \textit{Weather Forecast.} \textbf{18}, 1093--1108 (2003).

\bibitem{ref6} Li, L. \& Chakraborty, P. Slower decay of landfalling hurricanes in a warming world. \textit{Nature} \textbf{587}, 230--234 (2020).

\bibitem{ref7} Wang, S. \& Toumi, R. Recent migration of tropical cyclones toward coasts. \textit{Science} \textbf{371}, 514--517 (2021).

\bibitem{ref8} Li, Y. et al. Recent increases in tropical cyclone rapid intensification events in global offshore regions. \textit{Nat. Commun.} \textbf{14}, 5167 (2023).

\bibitem{ref9} Hersbach, H. et al. The ERA5 global reanalysis. \textit{Q. J. R. }\textit{Meteorol}\textit{. Soc.} \textbf{146}, 1999--2049 (2020).

\bibitem{ref10} Pathak, J. et al. FourCastNet: a global data-driven high-resolution weather model using adaptive Fourier neural operators. Preprint at \url{https://arxiv.org/abs/2202.11214} (2022).

\bibitem{ref11} Bi, K. et al. Accurate medium-range global weather forecasting with 3D neural networks. \textit{Nature} \textbf{619}, 533--538 (2023).

\bibitem{ref12} Lam, R. et al. Learning skillful medium-range global weather forecasting. \textit{Science} \textbf{382}, 1416--1421 (2023).

\bibitem{ref13} Chen, L. et al. FuXi: a cascade machine learning forecasting system for 15-day global weather forecast. \textit{npj}\textit{ Clim. Atmos. Sci.} \textbf{6}, 190 (2023).

\bibitem{ref14} Chen, K. et al. The operational medium-range deterministic weather forecasting can be extended beyond a 10-day lead time. \textit{Commun. Earth Environ.} \textbf{6}, 518 (2025).

\bibitem{ref15} Lang, S. et al. AIFS: ECMWF's data-driven forecasting system. Preprint at \url{https://arxiv.org/abs/2406.01465} (2024).

\bibitem{ref16} Kochkov, D. et al. Neural general circulation models for weather and climate. \textit{Nature} \textbf{632}, 1060--1066 (2024).

\bibitem{ref17} Price, I. et al. Probabilistic weather forecasting with machine learning. \textit{Nature} \textbf{637}, 84--90 (2025).

\bibitem{ref18} Bodnar, C. et al. A foundation model for the Earth system. \textit{Nature} \textbf{641}, 1180--1187 (2025).

\bibitem{ref19} Allen, A. et al. End-to-end data-driven weather prediction. \textit{Nature} \textbf{641}, 1172--1179 (2025).

\bibitem{ref20} Bauer, P., Thorpe, A. \& Brunet, G. The quiet revolution of numerical weather prediction. \textit{Nature} \textbf{525}, 47--55 (2015).

\bibitem{ref21} Magnusson, L. et al. ECMWF activities for improved hurricane forecasts. \textit{Bull. Am. }\textit{Meteorol}\textit{. Soc.} \textbf{100}, 445--458 (2019).

\bibitem{ref22} Cangialosi, J. P. et al. Recent progress in tropical cyclone intensity forecasting at the National Hurricane Center. \textit{Weather Forecast.} \textbf{35}, 1913--1922 (2020).

\bibitem{ref23} Ben Bouall{\`e}gue, Z. et al. The rise of data-driven weather forecasting: a first statistical assessment of machine learning-based weather forecasts in an operational-like context. \textit{Bull. Am. }\textit{Meteorol}\textit{. Soc.} \textbf{105}, E864--E883 (2024).

\bibitem{ref24} Rasp, S. et al. WeatherBench 2: a benchmark for the next generation of data-driven global weather models. \textit{J. Adv. Model. Earth Syst.} \textbf{16}, e2023MS004019 (2024).

\bibitem{ref25} DeMaria, M., Sampson, C. R., Knaff, J. A. \& Musgrave, K. D. Is tropical cyclone intensity guidance improving? \textit{Bull. Am. }\textit{Meteorol}\textit{. Soc.} \textbf{95}, 387--398 (2014).

\bibitem{ref26} Emanuel, K. Will global warming make hurricane forecasting more difficult? \textit{Bull. Am. }\textit{Meteorol}\textit{. Soc.} \textbf{98}, 495--501 (2017).

\bibitem{ref27} Wang, Y. \& Wu, C.-C. Current understanding of tropical cyclone structure and intensity changes: a review. \textit{Meteorol}\textit{. Atmos. Phys.} \textbf{87}, 257--278 (2004).

\bibitem{ref28} Kang, S. K. et al. The North Equatorial Current and rapid intensification of super typhoons. \textit{Nat. Commun.} \textbf{15}, 1793 (2024).

\bibitem{ref29} Fiorino, M. \& Elsberry, R. L. Some aspects of vortex structure related to tropical cyclone motion. \textit{J. Atmos. Sci.} \textbf{46}, 975--990 (1989).

\bibitem{ref30} Chan, J. C. L. The physics of tropical cyclone motion. \textit{Annu. Rev. Fluid Mech.} \textbf{37}, 99--128 (2005).

\bibitem{ref31} Montgomery, M. T. \& Smith, R. K. Paradigms for tropical cyclone intensification. \textit{Aust. }\textit{Meteorol}\textit{. }\textit{Oceanogr}\textit{. J.} \textbf{64}, 37--66 (2014).

\bibitem{ref32} Judt, F. \& Chen, S. S. Predictability and dynamics of tropical cyclone rapid intensification deduced from high-resolution stochastic ensembles. \textit{Mon. Weather Rev.} \textbf{144}, 4395--4420 (2016).

\bibitem{ref33} Emanuel, K. \& Zhang, F. On the predictability and error sources of tropical cyclone intensity forecasts. \textit{J. Atmos. Sci.} \textbf{73}, 3739--3747 (2016).

\bibitem{ref34} Bonavita, M. On some limitations of current machine learning weather prediction models. \textit{Geophys. Res. Lett.} \textbf{51}, e2023GL107377 (2024).

\bibitem{ref35} Charlton-Perez, A. J. et al. Do AI models produce better weather forecasts than physics-based models? A quantitative evaluation case study of Storm Ciar{\'a}n. \textit{npj}\textit{ Clim. Atmos. Sci.} \textbf{7}, 93 (2024).

\bibitem{ref36} DeMaria, M. et al. An operations-based evaluation of tropical cyclone track and intensity forecasts from artificial intelligence weather prediction models. \textit{Artif}\textit{. Intell. Earth Syst.} \textbf{4}, e240085 (2025).

\bibitem{ref37} Zhong, X. et al. FuXi-Extreme: improving extreme rainfall and wind forecasts with diffusion model. \textit{Sci. China Earth Sci.} \textbf{67}, 3696--3708 (2024).

\bibitem{ref38} Olivetti, L. \& Messori, G. Do data-driven models beat numerical models in forecasting weather extremes? A comparison of IFS HRES, Pangu-Weather, and GraphCast. \textit{Geosci}\textit{. Model Dev.} \textbf{17}, 7915--7962 (2024).

\bibitem{ref39} Hakim, G. J. \& Masanam, S. Dynamical tests of a deep learning weather prediction model. \textit{Artif}\textit{. Intell. Earth Syst.} \textbf{3}, e230090 (2024).

\bibitem{ref40} Pasche, O. C. et al. Validating deep-learning weather forecast models on recent high-impact extreme events. \textit{Artif}\textit{. Intell. Earth Syst.} \textbf{4}, e240033 (2025).

\bibitem{ref41} Pu, J., Mu, M., Feng, J. \& Li, H. Error growth dynamic and predictability of tropical cyclone in machine learning weather prediction model. Preprint at \url{https://arxiv.org/abs/2603.26165} (2026).

\bibitem{ref42} Niu, Z. et al. A regional artificial intelligence model for skillful typhoon prediction. \textit{npj}\textit{ Nat. Hazards} \textbf{3}, 61 (2026).

\bibitem{ref43} Mardani, M. et al. Residual corrective diffusion modeling for km-scale atmospheric downscaling. \textit{Commun. Earth Environ.} \textbf{6}, 124 (2025).

\bibitem{ref44} Jing, R. et al. TC-GEN: data-driven tropical cyclone downscaling using machine learning-based high-resolution weather model. \textit{J. Adv. Model. Earth Syst.} \textbf{16}, e2023MS004203 (2024).

\bibitem{ref45} Liu, H.-Y. et al. A hybrid machine learning/physics-based modeling framework for 2-week extended prediction of tropical cyclones. \textit{J. Geophys. Res. Mach. Learn. }\textit{Comput}\textit{.} \textbf{1}, e2024JH000207 (2024).

\bibitem{ref46} Niu, Z. et al. Machine-learning (ML)-physics fusion model accelerates the paradigm shift in typhoon forecasting with a CNOP-based assimilation framework. \textit{Geophys. Res. Lett.} \textbf{52}, e2025GL115926 (2025).

\bibitem{ref47} Huang, C. et al. Benchmark dataset and deep learning method for global tropical cyclone forecasting. \textit{Nat. Commun.} \textbf{16}, 5923 (2025).

\bibitem{ref48} Guo, S. et al. FuXi-TC: a generative framework integrating deep learning and physics-based models for improved tropical cyclone forecasts. \textit{npj}\textit{ Clim. Atmos. Sci.} \url{https://doi.org/10.1038/s41612-026-01501-w} (2026).

\bibitem{ref49} Alet, F. et al. Operational tropical cyclone forecasting with AI. \textit{Nature} \textbf{657}, 680--688 (2026).

\bibitem{ref50} Alet, F. et al. Skillful joint probabilistic weather forecasting from marginals. Preprint at \url{https://arxiv.org/abs/2506.10772} (2025).

\bibitem{ref51} Knapp, K. R., Kruk, M. C., Levinson, D. H., Diamond, H. J. \& Neumann, C. J. The International Best Track Archive for Climate Stewardship (IBTrACS): unifying tropical cyclone data. \textit{Bull. Am. }\textit{Meteorol}\textit{. Soc.} \textbf{91}, 363--376 (2010).

\bibitem{ref52} Lin, N., Emanuel, K., Oppenheimer, M. \& Vanmarcke, E. Physically based assessment of hurricane surge threat under climate change. \textit{Nat. Clim. Change} \textbf{2}, 462--467 (2012).

\bibitem{ref53} Dietrich, J. C. et al. Performance of the unstructured-mesh, SWAN+ADCIRC model in computing hurricane waves and surge. \textit{J. Sci. }\textit{Comput}\textit{.} \textbf{52}, 468--497 (2012).

\bibitem{ref54} Chavas, D. R., Lin, N. \& Emanuel, K. A model for the complete radial structure of the tropical cyclone wind field. Part I: comparison with observed structure. \textit{J. Atmos. Sci.} \textbf{72}, 3647--3662 (2015).

\bibitem{ref55} Sun, Y. Q. et al. Can AI weather models predict out-of-distribution gray swan tropical cyclones? \textit{Proc. Natl Acad. Sci. USA} \textbf{122}, e2420914122 (2025).

\bibitem{ref56} Sun, Y. Q., Hassanzadeh, P., Shaw, T., Pahlavan, H. A. \& Marchakitus, A. Predicting regional gray swans via translocation: AI weather models and Dubai's unprecedented 2024 rainfall. \textit{Sci. Adv.} \textbf{12}, eady9406 (2026).

\bibitem{ref57} Mu, M., Qin, B. \& Dai, G. AI model performances depend on adequate training data representing diverse physical mechanisms. \textit{Geophys. Res. Lett.} \textbf{53}, e2025GL121196 (2026).

\bibitem{ref58} Bonavita, M., H{\'o}lm, E., Isaksen, L. \& Fisher, M. The evolution of the ECMWF hybrid data assimilation system. \textit{Q. J. R. }\textit{Meteorol}\textit{. Soc.} \textbf{142}, 287--303 (2016).

\bibitem{ref59} Schenkel, B. A. \& Hart, R. E. An examination of tropical cyclone position, intensity, and intensity life cycle within atmospheric reanalysis datasets. \textit{J. Clim.} \textbf{25}, 3453--3475 (2012).

\bibitem{ref60} Hodges, K., Cobb, A. \& Vidale, P. L. How well are tropical cyclones represented in reanalysis datasets? \textit{J. Clim.} \textbf{30}, 5243--5264 (2017).

\bibitem{ref61} Bourdin, S., Fromang, S., Dulac, W., Cattiaux, J. \& Chauvin, F. Intercomparison of four algorithms for detecting tropical cyclones using ERA5. \textit{Geosci}\textit{. Model Dev.} \textbf{15}, 6759--6786 (2022).

\bibitem{ref62} Dulac, W., Cattiaux, J., Chauvin, F., Bourdin, S. \& Fromang, S. Assessing the representation of tropical cyclones in ERA5 with the CNRM tracker. \textit{Clim. Dyn.} \textbf{62}, 223--240 (2024).

\bibitem{ref63} Rahaman, N. et al. On the spectral bias of neural networks. In \textit{Proc. 36th International Conference on Machine Learning (ICML)} Vol. 97, 5301--5310 (PMLR, 2019).

\bibitem{ref64} Selz, T. \& Craig, G. C. Can artificial intelligence-based weather prediction models simulate the butterfly effect? \textit{Geophys. Res. Lett.} \textbf{50}, e2023GL105747 (2023).

\bibitem{ref65} Chattopadhyay, A., Sun, Y. Q. \& Hassanzadeh, P. Challenges of learning multi-scale dynamics with AI weather models: implications for stability and one solution. Preprint at \url{https://arxiv.org/abs/2304.07029} (2023).

\bibitem{ref66} Kurihara, Y., Bender, M. A. \& Ross, R. J. An initialization scheme of hurricane models by vortex specification. \textit{Mon. Weather Rev.} \textbf{121}, 2030--2045 (1993).

\bibitem{ref67} Kurihara, Y., Bender, M. A., Tuleya, R. E. \& Ross, R. J. Improvements in the GFDL hurricane prediction system. \textit{Mon. Weather Rev.} \textbf{123}, 2791--2801 (1995).

\bibitem{ref68} Liu, Q. et al. Vortex initialization in the NCEP operational hurricane models. \textit{Atmosphere} \textbf{11}, 968 (2020).

\bibitem{ref69} Ying, M. et al. An overview of the China Meteorological Administration tropical cyclone database. \textit{J. Atmos. Ocean. Technol.} \textbf{31}, 287--301 (2014).

\bibitem{ref70} Lu, X. et al. Western North Pacific tropical cyclone database created by the China Meteorological Administration. \textit{Adv. Atmos. Sci.} \textbf{38}, 690--699 (2021).

\bibitem{ref71} Wu, C.-C. \& Kuo, Y.-H. Typhoons affecting Taiwan: current understanding and future challenges. \textit{Bull. Am. }\textit{Meteorol}\textit{. Soc.} \textbf{80}, 67--80 (1999).

\bibitem{ref72} Huang, K.-C. \& Wu, C.-C. The impact of idealized terrain on upstream tropical cyclone track. \textit{J. Atmos. Sci.} \textbf{75}, 3887--3910 (2018).

\bibitem{ref73} Li, Y., Chan, J. C. L., Li, X., Feng, W. \& Zhang, Y. Challenges in forecasting Super Typhoon Yagi (2024). \textit{Trop. Cyclone Res. Rev.} \textbf{14}, 317--322 (2025).

\bibitem{ref74} Mouche, A. A. et al. Combined co- and cross-polarized SAR measurements under extreme wind conditions. \textit{IEEE Trans. }\textit{Geosci}\textit{. Remote Sens.} \textbf{55}, 6746--6755 (2017).

\bibitem{ref75} Mouche, A. et al. Copolarized and cross-polarized SAR measurements for high-resolution description of major hurricane wind structures: application to Irma category 5 hurricane. \textit{J. Geophys. Res. Oceans} \textbf{124}, 3905--3922 (2019).

\bibitem{ref76} Combot, C. et al. Extensive high-resolution synthetic aperture radar (SAR) data analysis of tropical cyclones: comparisons with SFMR flights and best track. \textit{Mon. Weather Rev.} \textbf{148}, 4545--4563 (2020).

\bibitem{ref77} Vinour, L. et al. Observations of tropical cyclone inner-core fine-scale structure using Sentinel-1 SAR data. \textit{Mon. Weather Rev.} \textbf{149}, 2903--2922 (2021).

\bibitem{ref78} Price, J. F. Upper ocean response to a hurricane. \textit{J. Phys. }\textit{Oceanogr}\textit{.} \textbf{11}, 153--175 (1981).

\bibitem{ref79} Zhang, Y. et al. Skilful nowcasting of extreme precipitation with NowcastNet. \textit{Nature} \textbf{619}, 526--532 (2023).

\bibitem{ref80} Pan, Y., Chen, Y.-P., Li, J.-X. \& Ding, X.-L. Improvement of wind field hindcasts for tropical cyclones. \textit{Water Sci. Eng.} \textbf{9}, 58--66 (2016).

\bibitem{ref81} Xu, Z. et al. Global tropical cyclone size and intensity reconstruction dataset for 1959--2022 based on IBTrACS and ERA5 data. \textit{Earth Syst. Sci. Data} \textbf{16}, 5753--5766 (2024).

\bibitem{ref82} Keisler, R. Forecasting global weather with graph neural networks. Preprint at \url{https://arxiv.org/abs/2202.07575} (2022).
\end{thebibliography}
\end{document}